\documentclass[amsmath,amssymb,preprint,aps,pra]{revtex4-2}
\usepackage[T1]{fontenc}
\usepackage[english]{babel}
\usepackage{graphicx}
\usepackage{amsmath,empheq}
\makeatletter
\usepackage{amssymb}

\usepackage{mathtools}
\usepackage{siunitx}
\usepackage{physics}
\AtBeginDocument{\RenewCommandCopy\qty\SI}
\usepackage{color,soul}
\usepackage[colorlinks=true,allcolors=blue]{hyperref}
\usepackage{cancel}
\usepackage{xfrac}
\usepackage{comment}

\usepackage{upgreek}
\usepackage[dvipsnames]{xcolor}
\usepackage{microtype}
\usepackage{xcolor}

\graphicspath{{./Figs/}}
\begin{document}
\title{Deterministic model of radiation reaction with photon statistics}

\date{\today}
\author{I.~Yu.~Kostyukov}
\email[Corresponding author: ]{kost@ipfran.ru}
\author{I.~I.~Artemenko}
\affiliation{Institute of Applied Physics of the Russian Academy of
    Sciences, 46 Ulyanov St., Nizhnny Novgorod 603950, Russia}

\begin{abstract}

The deterministic model of radiation reaction for relativistic electrons in a strong electromagnetic field is extended to include photon statistics. Starting from the kinetic equation, we derive a closed system of ordinary differential equations for the moments of the joint distribution of the electron energy and of the number of emitted photons. The system gives the mean photon number, its variance and the leading correction to Poisson statistics, the latter expressed through the second factorial cumulant. Comparison with first-principles Monte Carlo simulations shows that the mean photon number is reproduced to better than $1\%$ over the whole range $\chi_0 \le 2$ studied, whereas the accuracy of the closure for the energy variance and for the second factorial cumulant degrades as $\chi_0$ grows. Photon statistics matter when an electron emits only a few photons, which is the case for an electron beam interacting with a short laser pulse. The model is applied to both nonlinear and linear Compton scattering, the latter being the regime of Compton radiation sources. 

\end{abstract}

\maketitle

\section{Introduction}

The phenomenon of radiation reaction (RR) has attracted considerable attention for more than a century~\cite{abraham1904theorie,dirac1938classical}.  Nevertheless, even for describing the classical regime, several models have been developed that in some cases may contradict each other~\cite{burton2014aspects,dirac1938classical,landau2004theoretical,o2012radiation,mo1971new,bonnor1974new,sokolov2009renormalization}. The complete description of radiation reaction effects is possible within QED~\cite{ilderton2013radiation,di2012extremely,gonoskov2022charged,fedotov2023advances,popruzhenko2023dynamics,kostyukov2024physics}. Interest in RR effects has grown significantly thanks to progress in experiments with  relativistic electron beams and intense laser pulses, primarily using laser-plasma accelerators~\cite{poder2018experimental,cole2018experimental,los2026observation,mirzaie2024all}. In addition, large-scale international projects are being developed to study the effects of high-field physics, including the quantum regime of RR, using the infrastructure of standard electron accelerators that provide high beam quality~\cite{abramowicz2021conceptual,chen2022preparation,borysov2026prospects}.  RR is also expected to influence a variety of high-energy astrophysical environments, including relativistic current sheets, gamma-ray bursts, and pulsars/magnetars~\cite{jaroschek2009radiation,cerutti2014gamma,cerutti2016modelling}.

In classical electrodynamics, RR is commonly represented by the Lorentz--Abraham--Dirac equation~\cite{dirac1938classical} or the more physically consistent Landau--Lifshitz equation~\cite{landau2004theoretical}, which admits analytic solutions in simple field configurations such as a plane wave~\cite{piazza2008exact}. The classical approach is accurate when the quantum parameter
\begin{equation}
\label{chi}
    \chi=\frac{\sqrt{-\left(F^{\mu \nu}p_\nu\right)^2}}{mc B_{cr}}
\end{equation}
is small, $\chi\ll 1$ (practically, $\chi\lesssim 0.01$); the metric signature is $(+,-,-,-)$. Here $B_{cr} = m^2 c^3/(e\hbar)\approx4.41\times 10^9$~T is the critical magnetic field, $F^{\mu\nu}$ is the electromagnetic field tensor, $p^{\mu}$ is the electron four-momentum, $e$ and $m$ are the elementary charge and electron mass, and $c$ is the speed of light in vacuum. A second, independent requirement is that discreteness of emission be unimportant, i.e., that an electron radiate many photons so that stochasticity averages out.
The quantum regime of RR requires a QED treatment~\cite{moniz1977radiation, krivitskiui1991average, di2010quantum, meuren2011quantum, ilderton2013radiation,blackburn2020radiation}. It can be accompanied by many effects like stochastic broadening~\cite{neitz2013stochasticity}, straggling~\cite{shen1972energy, blackburn2014quantum, duclous2010monte}, quenching~\cite{harvey2017quantum}, "spin light"~\cite{bordovitsyn1995spin}, increased angular divergence~\cite{green2014transverse, vranic2016quantum}, spin-dependent electron scattering in strong laser field~\cite{geng2020spin,sun2022production,gong2025spin}  etc.

Experimentally, the standard configuration for studying RR is the collision of an electron beam with a laser pulse. In the electron rest frame the field is Lorentz-boosted, enhancing RR effects. A key parameter characterizing the laser field strength and the electron-photon interaction regimes is the dimensionless Lorentz-invariant 
\begin{equation}
\label{a0}
    a_0=\frac{e E_L}{m c \omega_L},
\end{equation}
where   $E_L$ and $\omega_L$ are the  laser field strengths and the laser frequency, respectively.  Early high-field RR experiments at SLAC used a $46.6$~GeV beam and a terawatt pulse ($a_0=0.5$), observing nonlinear Compton harmonics and electron-positron pair creation at $\chi\simeq 0.3$~\cite{bula1996observation,bamber1999studies}. More recently, laser--plasma electron accelerators, for which synchronization between the electron beam and the laser pulse is not a challenge,  enabled systematic studies of strongly nonlinear Compton scattering at facilities such as Gemini~\cite{poder2018experimental,cole2018experimental,los2026observation}.
The laser radiation was used to accelerate electrons in plasma and to provide Compton scattering with $a_0 \sim 10$ and $\chi \simeq 0.1$. The electron distribution function following the interaction with the laser pulse was measured and compared against the predictions of various radiation reaction models. Finally, all-optical experiments with a multi-petawatt laser at the CoReLS facility demonstrated strongly nonlinear Compton scattering with multi-GeV electrons at $\chi \approx 0.5$~\cite{mirzaie2024all}. The quality and reproducibility of laser-produced electron beams remain limited, which motivates projects such as LUXE and E-320 that combine high-intensity lasers with high-quality electron beams from conventional accelerators~\cite{abramowicz2021conceptual,borysov2026prospects}.

QED-PIC codes based on Monte Carlo (MC) methods with accurate probability rates are among the most accurate approaches to the numerical simulation of quantum RR for large numbers of charged particles interacting with strong electromagnetic fields \cite{duclous2010monte,elkina2011qed,gonoskov2015extended,wang2025qed}. They are, however, computationally expensive. A second approach solves the kinetic equation approximately, in the form of the Fokker--Planck equation~\cite{niel2018quantum}, and by other methods \cite{elkina2026aggregating}. This approach allows one to describe the evolution of the mean energy and of the energy spread of an electron beam in an ultrahigh-intensity laser pulse accurately, but this need not hold for higher-order moments. A further reduction is the quantum-corrected deterministic model, formulated as ordinary differential equations for the moments of the electron distribution function~\cite{niel2018quantum,shekhanov2026relativistic}. Its first-moment equation governs the mean energy per beam electron and is the Landau--Lifshitz equation with a quantum correction factor (the Gaunt factor). The equation is widely used to estimate the electron energy when the radiative losses play a key role~\cite{yoffe2015longitudinal, kirk2009pair, bulanov2013electromagnetic, kostyukov2016production, poder2018experimental}.

To ensure that RR effects are as pronounced as possible in an experiment, it is desirable to use ultra-high-power laser pulses. Currently, pulse compression is the most natural method for increasing laser power. This approach results in ultra-short laser pulses, which means that an electron interacting with such pulses emits only a small number of photons. Under these conditions, stochastic effects associated with radiation play a key role. The electron distribution function resulting from an interaction with an ultra-short, high-power laser pulse can be complex—potentially even non-monotonic \cite{zhang2023quantum}. A description based solely on the first two moments (mean energy and energy variance) is insufficient in this case. An approach based on decomposing the distribution function into electron fractions—categorized by the number of emitted photons—can provide a more comprehensive description \cite{zhang2023quantum,artemenko2023continuous,artemenko2025statistical}. This method requires knowledge of the statistics governing the distribution of electrons according to the number of photons emitted, as well as the contribution of each fraction. Such an approach has been employed in previous work, which assumed a Poisson distribution. However, as noted by Glauber~\cite{glauber1951some}, a Poisson distribution arises only when the emission events are statistically independent; radiation reaction correlates them and therefore causes deviations from it. The quantum corrections to the Poisson distribution were discussed in Ref.~\cite{artemenko2025statistical}. 

Compton scattering of an intense laser pulse off a relativistic electron beam also underlies compact, tunable and quasi-monochromatic X-ray and $\gamma$-ray sources~\cite{esarey1993nonlinear,krafft2010compton,albert2016applications}, demonstrated both in the quasi-linear~\cite{rykovanov2025role,powers2014quasi} and in the nonlinear~\cite{sarri2014ultrahigh} regimes. Such sources are usually operated at $a_0 \lesssim 1$, where an electron emits far fewer than one photon per collision; the figures of merit are then the photon yield per electron and its fluctuations rather than the mean radiative energy loss. The formalism developed below applies directly in this regime once the Klein--Nishina emission rate replaces the locally constant field one, and it quantifies the departure of the photon-number distribution from the Poisson law caused by a large recoil in an individual scattering event.

In this work we derive, directly from the kinetic equation, a closed deterministic system for the moments of the \,joint\, distribution of electron energy and emitted-photon number. The resulting ordinary differential equations describe energy evolution and photon statistics on the same footing and give direct access to observables such as the mean photon number, its variance, and the leading non-Poisson correction.

The article is structured as follows. Section~\ref{sec:theory} derives the moment equations, including photon statistics, for an electron beam radiating in a magnetic field. Section~\ref{sec:on_lasers} extends the formalism to an electron beam interacting with a laser pulse in the strongly nonlinear Compton regime, and Section~\ref{sec:linear_compton} to linear Compton scattering. Section~\ref{sec:simulations} benchmarks the model against first-principles MC simulations. Finally, Section~\ref{sec:conclusion} discusses the results.

\section{Electron distribution moments including photon statistics for an electron beam in a magnetic field}\label{sec:theory}

Consider a relativistic electron beam that propagates through a uniform static magnetic field and emits radiation.
Inter-electron interactions and pair photoproduction (the Breit--Wheeler process) are neglected, so that the electron energy changes only through photon emission. For an ultrarelativistic electron moving perpendicular to the field, the parameter $\chi$ can be considered as the normalized electron energy $\chi = \varepsilon B / m c^2 B_{cr}$, where $\varepsilon$ is the electron energy and $B$ is the magnetic field strength. The kinetic equation for the electron distribution function is \cite{elkina2011qed,neitz2013stochasticity,niel2018quantum}
\begin{eqnarray}\label{eq:full_boltzmann_equation}
    \frac{\partial f (t,\chi)}{\partial t} &=& \int_{0}^{\infty}\limits w(\varkappa,\chi+\varkappa)f(t,\chi+\varkappa) d\varkappa 
    \nonumber
    \\
    &-& W(\chi)f(t,\chi),
    \label{kinetic}
\\ 
    W(\chi) &=& \int_0^{\chi} w(\varkappa,\chi)d\varkappa, 
\\    
    \int_0^\infty f(t,\chi) d\chi &=& 1,     
\end{eqnarray}
where $\varkappa = \hbar \omega B / m c^2 B_{cr}$ is the normalized photon energy, and $w(\varkappa, \chi)$ and $W(\chi)$ are the differential and total probability rates of photon emission by a relativistic electron in the external field. The right-hand side of the kinetic equation is the collision operator describing the recoil due to photon emission.

The electron distribution function can be decomposed as a sum of functions $f_n(t,\chi)$, where each $f_n$ represents the distribution function of the fraction of electrons that have emitted exactly $n$ photons.
Therefore, at any given moment of time
\begin{equation}\label{eq:f_into_sum}
    f(t,\chi) = \sum_{n=0}^{\infty} f_n(t,\chi).
\end{equation}
Substituting this expression into Eq.~\eqref{eq:full_boltzmann_equation}, we can formulate the following system of equations
\begin{eqnarray}\label{eq:boltzmann_system}
\frac{\partial f_0(t,\chi)}{\partial t} &=& -W(\chi) f_0(t,\chi), \label{eq:boltzmann_system_0}
\\
\frac{\partial f_1(t,\chi)}{\partial t} &=& \int_{0}^{\infty}\limits w(\varkappa,\chi + \varkappa) f_0(t,\chi + \varkappa) d\varkappa 
\nonumber
\\
&-& W(\chi)f_1(t,\chi), \label{eq:boltzmann_system_1}
\\
& ...\label{empty1}
\nonumber
\\
\frac{\partial f_n(t,\chi)}{\partial t} &=& \int_{0}^{\infty}\limits w(\varkappa,\chi+\varkappa)f_{n-1}(t,\chi+\varkappa) d\varkappa
\nonumber
\\
&-&  W(\chi)f_n(t,\chi).\label{eq:boltzmann_system_n}
\end{eqnarray}
One can define the number of electrons that have emitted exactly $n$ photons as follows
\begin{eqnarray}\label{eq:Nn_definition}
    N_n(t) &=& N_e P_n(t),
    \\
    P_n(t) &=& \int_{0}^{\infty}\limits f_n(t,\chi) d\chi, 
    \\
    \sum_{n=0}^{+\infty} P_n (t) &=& 1, 
    \label{Pn1}
\end{eqnarray}
where $N_e$ is the number of the electrons in the beam, $P_n(t)$ is the distribution of the electrons over number of the emitted photons.

Expanding the gain term in powers of $\varkappa$, the collision operator can be formally written as an infinite series (the Kramers--Moyal expansion)~\cite{niel2018quantum}
\begin{eqnarray}
\frac{\partial f_{n}(\chi,t)}{\partial t} & = & \sum_{k=1}^{\infty}\frac{1}{k!}\frac{d^{k}}{d\chi^{k}}\left[M_{k}(\chi)f_{n-1}(\chi,t)\right]
\nonumber
\\
&+& M_0(\chi)\left[f_{n-1}(\chi,t)-f_{n}(\chi,t)\right],
\label{kef2}
\end{eqnarray}
where
\begin{equation}
M_{k}(\chi)  =  \int_{0}^{\chi}\varkappa^{k}w(\varkappa,\chi)d\varkappa, \;\;
M_{0}(\chi)  =  W(\chi) 
\end{equation}
are the moments of the electron radiation spectrum.
To characterize the beam we introduce two energy moments and two photon-number moments of the electron distribution function,
\begin{eqnarray}
\mu (t) & = & \left\langle  \chi (t) \right\rangle, 
\label{eq:average_chi_t}
\\
\sigma_\chi^2 (t)  & = & \left\langle  \chi^2 (t) \right\rangle - \mu^2(t),
\label{eq:average_sigma_chi_t}
\\
N(t) & = & \left\langle  n \right\rangle = \sum_{n=0}^\infty n P_n(t),
\label{N}
\\
\sigma_N^2 (t)  & = & \left\langle  n^2 \right\rangle - \left\langle  n \right\rangle^2 = \sum_{n=0}^\infty n^2 P_n(t) - N^2(t),
\label{sigma_n}
\end{eqnarray}
where the averaging procedure is defined as follows
\begin{equation}
\left\langle A\right\rangle  \equiv \sum_{n=0}^{\infty}\int_{0}^{\infty}A(n,\chi)f_{n}(\chi,t)d\chi.
\end{equation}
The physical meaning of these moments is simple: $\mu(t)$ is the mean electron energy in the beam, $\sigma_\chi^2(t)$ is its energy spread, $N(t)$ is the mean number of photons emitted per beam electron and $\sigma_N^2 (t)$ is the variance of that number. It is also convenient to use the Fano factor $\sigma_N^2/N = 1 + k_2/N$, which is equal to unity for Poisson statistics; $k_2$ is defined below.

Integrating the kinetic equation given by Eq.~\eqref{kef2} the equations for the moments can be derived (see Appendix~A):
\begin{align}
&\frac{d\mu}{dt}  =  -M_{1}-\frac{1}{2}\sigma_\chi^2 \ddot{M}_{1},
\label{m1}
\\
&\frac{d \sigma_\chi^2}{dt}  =  M_2 + \left( \frac{\ddot{M}_{2}}{2} - 2\dot{M}_1 \right)\sigma_\chi^2 ,
\\
&\frac{d N}{dt}  =  M_{0}+\frac{1}{2}\sigma_\chi^2 \ddot{M}_{0},
\\
&\frac{d k_2}{dt}  =  2\dot{M}_0 q_1 + \ddot{M}_0 q_2,
\\
&\frac{dq_{1}}{dt}  =   \sigma_\chi^2  \dot{M}_{0} -M_{1} -\dot{M}_{1} q_{1} - \frac{1}{2} \ddot{M}_{1} \left(q_2 + \sigma_\chi^2 \right),
\\
&\frac{dq_2}{dt}  =  M_{2} + \dot{M}_2 q_{1} + \left( \frac{\ddot{M}_{2}}{2} - 2\dot{M}_1 \right) \left(q_2+\sigma_\chi^2\right) + \ddot{M}_1 \sigma_\chi^2 q_1 ,
 \label{m4}
\end{align}
where $M_i = M_i(\mu)$ and $k_2 = \sigma_N^2 - N$ is the second factorial cumulant of the photon-number distribution, which measures the departure of its variance from the Poisson value~\cite{johnson2005univariate,kambly2011factorial}. For a Poisson distribution all factorial cumulants beyond the first vanish, so nonzero $k_2$ directly signals correlations between emission events~\cite{kambly2011factorial}.
The mixed cumulants $q_1$ and $q_2$ characterize correlations between the number of emitted photons and the electron energy:
\begin{equation}
    q_1=\operatorname{Cov}(n,\delta_\chi),
    \qquad
    q_2=\operatorname{Cov}(n,\delta_\chi^2),
\end{equation}
where $\delta_\chi = \chi - \mu$ and $\operatorname{Cov}(A,B)=\langle AB\rangle-\langle A\rangle\langle B\rangle$.
Equations~\eqref{m1}--\eqref{m4} form a closed system of ordinary differential equations that can be solved numerically.

They are obtained by expanding the recoil moments $M_i(\chi)$ about the mean value $\mu$ to second order in $\delta_\chi $, which requires a narrow energy distribution. The exact moment equations (Appendix~\ref{sec:appendix_1}) follow directly from the integral collision operator; equivalently, all terms with $k\ge3$ in Eq.~\eqref{kef2} integrate to zero against $1$, $\chi$, $\chi^2$, $n$, $n\chi$ and $n\chi^2$, so no small-recoil assumption enters at this stage and the only approximation is the closure of the moment hierarchy. This statement should not be over-interpreted: the third recoil moment $M_3$ is precisely the source of the skewness $\langle \delta_\chi^3\rangle$ of the energy distribution, which the closure discards. The closure neglects $\langle \delta_\chi^3\rangle$, $\langle \delta_\chi^4\rangle-3(\sigma_\chi^2)^2$, $\operatorname{Cov}(n,\delta_\chi^3)$ and higher terms, where $\delta_n = n-N$, while it retains the mixed cumulant $q_2$, which is itself of third order in the joint fluctuations of $n$ and $\chi$. The accuracy of the closure therefore depends not only on the width of the electron-energy distribution but also on the size of the neglected higher-order correlations, and it is not guaranteed to improve when individual cumulants of higher order are added to the hierarchy.

In the classical limit $\chi \to 0$, the probability rate $W$ becomes independent of $\chi$, and the photon-number distribution is Poissonian~\cite{artemenko2025statistical},
\begin{equation}
P_n(t) = \frac{N^n(t) \exp\left[-N(t)\right]}{n!}    .
\end{equation}
This is a well-known consequence of the emission events being uncorrelated, and hence independent, when recoil is neglected~\cite{glauber1951some}. For a Poisson distribution $k_2 = 0$. Beyond the classical limit, $k_2 \neq 0$, and the departure from Poisson statistics caused by radiation reaction is conveniently written as a Charlier expansion about the Poisson law,
\begin{eqnarray}\label{eq:poisson_with_correction}
P_n(t) &=& \frac{N^n(t) e^{-N(t)}}{n!}
\nonumber
\\
&\times & \left\{ 1+\frac{k_2(t)}{2} \left[ \frac{n(n-1)}{N^2(t)} - \frac{2 n}{N(t)}+1\right] \right\}   
\label{Pn}
\end{eqnarray}
The coefficient $k_2/2$ is fixed by the requirements $\sum_n P_n = 1$, $\langle n \rangle = N$ and $\langle n(n-1)\rangle - N^2 = k_2$. The bracket in Eq.~\eqref{Pn} is proportional to the second Charlier polynomial~\cite{szeg1939orthogonal}. Being a truncated expansion, Eq.~\eqref{Pn} is accurate in the central part of the distribution and may become inaccurate (for $k_2<0$, even negative) in its far tails. Equation~\eqref{Pn} agrees with the result obtained for the short-time dynamics in the limit $\chi \ll 1$ in Ref.~\cite{artemenko2025statistical} (see Appendix~\ref{sec:appendix_2}).

\section{Extension to a laser field. Nonlinear Compton scattering }\label{sec:on_lasers}

The results of Section~\ref{sec:theory} were derived for a uniform static magnetic field. The model can also be extended to the interaction of an electron beam with a relativistically strong laser field, $a_{\max} \gg 1$, where $a_{\max}$ is the maximum value of $a_0 (\mathbf{r},t)$ in the laser pulse. We again assume that the electron energy changes solely through radiative losses, here due to nonlinear Compton scattering. It is convenient to introduce the normalized electron energy
\begin{equation}
\overline{\chi} =  \frac{2 a_{\max} \varepsilon }{a_{cr} m c^2},
\label{chibar}
\end{equation}
instead of $\chi$, since the laser field amplitude varies in space and time. Here $a_{cr} = m c^2 / \hbar \omega_L$ is the normalized field strength corresponding to the QED critical field, and the collision is taken to be head-on. In the ultrarelativistic limit $\varepsilon / m c^2 \gg 1$, one then has $\chi (t) \simeq a(t) \overline{\chi}$, where 
\begin{equation}
a(t) = \frac{|a_0(\mathbf{r}(t),t)|}{a_{\max}}
\label{at}
\end{equation}
is the instantaneous normalized field amplitude seen by the electron and $\mathbf{r}(t)$ is the electron trajectory. 
The kinetic equation~\eqref{kinetic} takes the following form
\begin{eqnarray}
    \frac{\partial f (t,\overline{\chi})}{\partial t} &=& \int_{0}^{\infty}\limits w \left(\overline{\varkappa},\overline{\chi}+\overline{\varkappa}, a(t) \right) f(t,\overline{\chi}+\overline{\varkappa}) d\overline{\varkappa} 
    \nonumber
    \\
    &-& W\left(\overline{\chi}, a(t) \right) f(t,\overline{\chi}),
    \label{kinetic2}
\end{eqnarray}
where $\overline{\varkappa} = 2 \hbar \omega a_{\max} / (a_{cr} m c^2 )$ is the normalized photon energy,  $w$ and $W$ are the differential probability and the total probability of photon emission by a relativistic electron in a strong electromagnetic field, respectively,  in the local constant field approximation (LCFA) \cite{katkov1998electromagnetic}
\begin{eqnarray}
\label{eq:differential_probability}
    w\left(\overline{\varkappa},\overline{\chi}, a \right) & = &   \frac{dW}{d\overline{\varkappa}} 
    \nonumber
    \\
    &=& \frac{2 W_0}{5\pi\overline{\chi}^2}  \left[ Y \;\text{K}_{2/3}\left(X \right) - \int_{X}^{\infty}\limits\!\! \text{K}_{1/3}(l)dl \right],
    \label{w}
    \\
    W \left(\overline{\chi}, a \right)  &=&  \frac{2W_0}{15\pi\overline{\chi}} \int_0^{\infty}\limits\! \frac{5l^2 + 7l + 5}{ (1+l)^3}\text{K}_{2/3}\!\left(\frac{2}{3} \frac{l}{a\overline{\chi}} \right)\!\! dl,
    \label{W}
    \\
    W_0 &=& \frac{5 \alpha m c^2 a_{\max}}{\sqrt{3} \hbar  a_{cr}},
    \\
   X &=& \frac{2}{3 a \overline{\chi} }\frac{\overline{\varkappa}}{\overline{\chi}-\overline{\varkappa}},
     \\
   Y &=& \frac{\overline{\varkappa}^2-2 \overline{\varkappa} \overline{\chi} + 2 \overline{\chi}^2 }{\overline{\chi} \left( \overline{\chi}-\overline{\varkappa} \right)} ,
\end{eqnarray}
where $\text{K}_n$ is the modified Bessel function of the second kind of order $n$, $l$ is the integration variable, $\varkappa = a(t) \overline{\varkappa}$ is the photon quantum parameter and $\alpha = e^2 / \hbar c$ is the fine-structure constant. With this choice, $W_0$ is the classical ($\chi\to0$) photon emission rate at the peak amplitude $a=1$, so that $W\to a W_0$ for $a\overline{\chi}\to0$.

The master equations for nonlinear Compton scattering follow from Eqs.~\eqref{m1}--\eqref{m4} by the substitution $M_n^{(k)} \to a^{k+1-n} M_n^{(k)}(a \overline{\mu})$, where $\overline{\mu}$ and $\overline{\sigma}^2_{\chi}$ are the first two moments of $f(\overline{\chi},t)$. The rule follows from $\chi = a \overline{\chi}$ and $\varkappa = a \overline{\varkappa}$: one power of $a$ comes from the rate prefactor, $a^{-n}$ from $\overline{\varkappa}^{\,n}$, and $a^{k}$ from $\partial^k/\partial\overline{\chi}^{\,k} = a^k \partial^k/\partial\chi^k$. The result is

\begin{eqnarray}
\frac{d\overline{\mu}}{d\tau}  &=&  -M_{1}- a^2 \frac{1}{2} \overline{\sigma}_\chi^2 \ddot{M}_{1},
\label{ml1}
\\
\frac{d \overline{\sigma}_\chi^2}{d\tau}  &=&   \frac{M_2}{a} + a\left( \frac{\ddot{M}_{2}}{2} - 2\dot{M}_1 \right) \overline{\sigma}_\chi^2,
\label{eq:sigmal_chi_1}
\\
\frac{d N}{d\tau}  &=&  a M_{0}+\frac{a^3}{2}\overline{\sigma}_\chi^2 \ddot{M}_{0},
\label{eq:nl_1}
\\
\frac{d k_2}{d\tau}  &=&  2 a^2 \dot{M}_0 q_1 + a^3 \ddot{M}_0 q_2,
\label{eq:k2l_1}
\\
\frac{dq_{1}}{d\tau}  &=&   a^2 \overline{\sigma}_\chi^2  \dot{M}_{0} -M_{1} -a \dot{M}_{1} q_{1} - \frac{a^2}{2} \ddot{M}_{1} \left(q_2 + \overline{\sigma}_\chi^2 \right),
\\
\frac{dq_2}{d\tau}  &=&  \frac{M_2}{a} + \dot{M}_2 q_{1} + a\left( \frac{\ddot{M}_{2}}{2} - 2\dot{M}_1 \right) \left(  q_2  + \overline{\sigma}_\chi^2\right) 
\nonumber
\\
&+& a^2 \ddot{M}_1 \overline{\sigma}_\chi^2 q_1 ,
 \label{ml4}
\end{eqnarray}
where $\tau = W_0 t$, $M_n = M_n (a \overline{\mu})$, the term $M_2/a$ is regular for $a\to0$ since $M_2(\chi)\propto\chi^4$, and 
\begin{eqnarray}
M_{n}(\chi) & =&  \int_{0}^{\chi} \varkappa^{n}\frac{w(\varkappa,\chi,a=1)}{W_0} d\varkappa,
\\
M_0(\chi) & =&  \frac{2}{5\pi}\int_{0}^{\infty} \frac{ 45 \chi^2 l^2+42 \chi l+20 }{(3 \chi l+2)^3} K_{2/3}(l) dl,
\\
M_1(\chi) & =&  \frac{12 \chi^2}{5\pi} \int_{0}^{\infty} 
\frac{l\left(18 \chi^2 l^2+15 \chi l +8\right) }{(3 \chi l+2)^4} K_{2/3}(l) dl,
\\
M_2(\chi) & =&  \frac{6 \chi^4}{5\pi} \int_{0}^{\infty} 
\frac{l^2\left(99 \chi^2 l^2 + 78 \chi l + 44\right)  }{(3 \chi l +2)^5} K_{2/3}(l) dl.
\label{mm2}
\end{eqnarray}
The functions $M_n(\chi)$ are normalized such that $M_0(0)=1$; their asymptotics are discussed in Ref.~\cite{blackburn2024analytical}.

Equations~\eqref{ml1}--\eqref{mm2} form a closed system of ordinary differential equations describing the evolution of the electron distribution moments during nonlinear Compton scattering. As expected, the master equations~\eqref{ml1}--\eqref{ml4} for the laser field are non-autonomous, in contrast to Eqs.~\eqref{m1}--\eqref{m4} for the magnetic field.
Eqs.~\eqref{m1}--\eqref{m4} for the magnetic field are reproduced for $a(t)=1$, $2 a_{\max} \rightarrow B$ and $a_{cr} \rightarrow B_{cr} $, where $B$ is the strength of the magnetic field; then $\overline{\mu}$ coincides with $\mu$ adopted in Sec.~\ref{sec:theory}, and time is measured in units of $W_0^{-1}$, the inverse classical emission rate. 

\section{THE DYNAMICS OF THE MOMENTS FOR LINEAR COMPTON SCATTERING}
\label{sec:linear_compton}

Let us consider the linear regime of Compton scattering ($a_0 \ll 1$). For an initially unpolarized electron interacting
with a linearly polarized laser pulse, the double-differential emission probability rate per unit laboratory time, summed over the final electron spin and photon polarization states, is given by
\begin{align}
    \frac{d^2W}{ds\,d\phi}     &=
    \frac{\alpha a_0^2\omega_L     (1-\beta\cos\psi_{\mathrm{col}})}     {8\pi(1+\eta s)^2}
    \nonumber\\
    &\quad\times     \left[         1+\eta s+\frac{1}{1+\eta s}         -8s(1-s)\cos^2\phi     \right],
    \label{eq:linear_emission_rate_double}
\end{align}
where $\phi$ is the azimuthal scattering angle, measured between the photon scattering plane and the polarization direction of the incident photon in the instantaneous electron rest frame, $\psi_{\mathrm{col}}$ is the angle between the electron velocity and the laser propagation direction in the laboratory frame ($\psi_{\mathrm{col}}=\pi$ for a head-on collision), and $\beta=|\mathbf{v}|/c$. Here the dimensionless Compton recoil parameter $\eta$ is defined as
\begin{equation}
    \eta=     (1-\beta\cos\psi_{\mathrm{col}})     \frac{2\gamma\hbar\omega_L}{mc^2},
    \label{eq:eta_def}
\end{equation}
and the dimensionless angular variable is
\begin{equation}
    s=     \frac{1-\cos\zeta}     {2\gamma^2     (1-\beta\cos\psi_{\mathrm{col}})     (1-\beta\cos\theta)},
    \label{s}
\end{equation}
where
\begin{equation}
    \cos\zeta=     \cos\psi_{\mathrm{col}}\cos\theta+     \sin\psi_{\mathrm{col}}\sin\theta     \cos\phi_d
\end{equation}
is the angle between the incident and outgoing photon directions, $\theta$ is the photon emission angle relative to the electron velocity in the laboratory frame, $\phi_d$ is the laboratory azimuthal angle measured from the electron--laser collision plane, $\gamma = \varepsilon / mc^2$ is the Lorentz factor of the electron. 

For a head-on collision, $\psi_{\mathrm{col}}=\pi$, so that $1-\beta \cos \psi_{\mathrm{col}} = 1+\beta \simeq 2$, and $\theta \ll 1$ for ultrarelativistic electrons. Integrating Eq.~\eqref{eq:linear_emission_rate_double} over the azimuthal angle $\phi$, one obtains the emission probability rate~\cite{katkov1998electromagnetic} (see also Appendix~C)
\begin{align}
    \frac{dW}{ds}     &=     \frac{ A(t) }     {(1+\eta s)^2}
   \left[ g(s) +\frac{1}{2}\frac{(\eta s)^2}{1+\eta s}            \right],
    \label{eq:linear_emission_rate_1}
    \\
    A(t) &= \alpha \omega_L a_0^2(\mathbf{r}(t),t),
    \\
    g(s) &= 1-2s+2s^2,
    \\
    s &= \frac{1}{1+\gamma^2 \theta^2},
    \label{sl}
    \\
    \eta &=\frac{4\gamma \hbar \omega_L}{mc^2},
\end{align}
where the electron trajectory is approximated by the straight line $\mathbf{r}(t) \simeq \mathbf{n}_{el} c t + \mathbf{r}_0$ with unit vector $\mathbf{n}_{el}$. The probability therefore depends on the electron energy and the emission angle only through their product $\gamma\theta$. The normalized energy of the Compton photon is
\begin{equation}
\nu \equiv \frac{\hbar \omega_C}{mc^2} =  \gamma \frac{ \eta s}{1 + \eta s }.
\end{equation}
The terms with $\eta$ are responsible for the quantum corrections caused by recoil, and the classical limit corresponds to $\eta =0 $. 

Following the approach developed for the nonlinear Compton scattering regime, we introduce a set of statistical quantities characterizing the joint evolution of the electron-energy and photon-number distributions. In the linear regime, the electron Lorentz factor $\gamma$ is chosen as the independent electron-energy variable. Let $f_n(\gamma,t)$ denote the joint probability density of finding an electron with Lorentz factor $\gamma$ that
has emitted exactly $n$ photons by time $t$. 
Formally, the kinetic equation for $f_n(\gamma,t)$ can be written as
\begin{eqnarray}
\frac{\partial f_n(t,\gamma)}{\partial t} &=& \int_{\gamma}^{\infty}\limits w(\gamma' - \gamma,\gamma')f_{n-1}(t,\gamma') d\gamma' 
\nonumber
\\
&-& W(\gamma)f_n(t,\gamma),
\label{ke_lc}
\\
w(\nu,\gamma) &=& \left. \frac{d W}{d s} \frac{d s}{d \nu} \right|_{s=s(\nu,\gamma)},
\\
W(\gamma) &=& \int^1_0 ds \frac{dW}{ds}.
\end{eqnarray}
The distribution satisfies the normalization condition
\begin{equation}
    \sum_{n=0}^{\infty}  \int_1^\infty f_n(\gamma,t)\,d\gamma=1.
\end{equation}
In the nonlinear regime ($a_0 \gg 1$) the photon formation length is much smaller than the laser wavelength and emission can be treated as instantaneous. This is not the case in the linear regime, where the formation length may be comparable to the laser pulse length. Equation~\eqref{ke_lc} then describes multiphoton emission as a sequence of independent first-order (single-Compton) events, each governed by the cycle-averaged rate. For a pulse containing many carrier cycles this sequential (``two-step'') contribution to the emission of $n\ge2$ photons dominates, since it grows as the $n$-th power of the number of cycles traversed, while the remaining one-step contributions grow more slowly. Equation~\eqref{ke_lc} is therefore expected to be accurate for the multi-cycle pulses considered below. 

We again restrict ourselves to the first two energy moments and the first two photon-number moments of the electron distribution. Expanding the collision operator and retaining two terms, the kinetic equation becomes
\begin{eqnarray}
  \frac{\partial f_n}{\partial t}
  &=& \frac{\partial }{\partial \gamma} \left(M_1f_{n-1} \right)
  +\frac{1}{2}\frac{\partial^2  }{\partial\gamma^2} \left(M_2f_{n-1} \right)
  \nonumber
  \\
  &+& M_0\left(f_{n-1}-f_n\right),
  \label{ke-lc-m}
\end{eqnarray}
where $M_m$ are the moments of the emission spectrum (recoil moments)
\begin{eqnarray}
  M_m(\gamma,t) &=&     \gamma^m\int_0^1  \left(  \frac{\eta s}{1+\eta s} \right)^m  \frac{dW}{ds}\,ds,
  \label{Milc}
  \\
  M_0(\gamma ,t) &=& \frac{2}{3} A(t)\left[ 1 - \eta + O \left( \eta^2\right) \right],
    \\
M_1(\gamma ,t) &=&  \frac{1}{3} A(t) \eta \gamma  \left[ 1 -\frac{21}{10}\eta  + O \left( \eta^2\right) \right],
    \\
M_2(\gamma ,t) &=& \frac{7}{30} A(t) \eta^2 \gamma^2 \left[1 - \frac{22}{7} \eta +  O \left( \eta^2\right) \right].
\end{eqnarray}
As in Sec.~\ref{sec:theory}, the terms of the expansion with $k\ge3$ do not contribute to the moment equations considered here.

As in the case of nonlinear Compton scattering, the averaged variables can be introduced
\begin{align}
    \mu &= \langle\gamma\rangle, \qquad  \sigma_\gamma^2  =\langle \delta_\gamma^2 \rangle,
        \\
   q_1 &= Cov(n, \delta_\gamma ), \qquad  q_2 = Cov(n, \delta_\gamma^2 ),
\qquad     \delta_\gamma = \gamma - \mu
\end{align}
and the quantities $N$ and $\sigma_N^2$ are defined by Eqs.~\eqref{N} and \eqref{sigma_n}. 
Proceeding as in the nonlinear regime---assuming a sufficiently narrow electron-energy distribution and neglecting higher-order central and mixed moments---one recovers Eqs.~\eqref{m1}--\eqref{m4} unchanged, now with $M_i = M_i(\mu,t)$ given by Eq.~\eqref{Milc}, with a dot denoting a derivative with respect to $\gamma$, and with $\sigma_\chi^2 \rightarrow \sigma_\gamma^2$. All recoil moments are proportional to the single time-dependent factor $A(t)$, so the form of Eqs.~\eqref{m1}--\eqref{m4} is preserved for a laser pulse in the linear regime. This is not the case in the nonlinear regime, where $M_i$ depends on the time-dependent field amplitude in a more complicated way.

An important limiting case of the resulting system is the Thomson regime. According to Eq.~\eqref{eq:thomson_total_rate}, for ultrarelativistic electrons with fixed collision geometry and a common prescribed laser exposure, the total emission probability rate becomes independent of the electron energy to
leading order in $\eta$. Consequently, $\dot{M}_0 \simeq \ddot{M}_0 \simeq 0$, and the equation for $k_2$ in the system~\eqref{m1}--\eqref{m4} yields $dk_2/dt \simeq 0$. For an initially zero photon number, this gives $k_2(t)\simeq0$ and, therefore, $\sigma_n^2(t)\simeq N(t)$. In the energy-independent-rate limit, the photon emission process corresponds to an inhomogeneous Poisson process with a time-dependent intensity determined by the laser envelope.

When the mean photon number is small, $N\ll1$, the leading departure from Poisson statistics can also be obtained without the closure. To leading order in $N$, only electrons that have emitted one photon contribute to $\operatorname{Cov}(n,M_0)$, and integration of $dk_2/dt=2\operatorname{Cov}(n,M_0)$ over the pulse gives
\begin{equation}
k_2 \simeq N^2\left[\frac{\left\langle W(\gamma_0-\nu)\right\rangle_\nu}{W(\gamma_0)}-1\right],
\label{k2_smallN}
\end{equation}
where the average is taken over the single-emission spectrum at the initial Lorentz factor $\gamma_0$. Since the recoil moments are proportional to the common factor $A(t)$, Eq.~\eqref{k2_smallN} does not depend on the pulse envelope; it implies $k_2/N\propto N$ for a given electron energy. The closed system~\eqref{m1}--\eqref{m4} reproduces Eq.~\eqref{k2_smallN} with $\langle W(\gamma_0-\nu)\rangle_\nu$ replaced by its second-order Taylor expansion, $k_2 \simeq N^2\,(-\dot{M}_0 M_1 + \ddot{M}_0 M_2/2)/M_0^2$.

At finite values of the recoil parameter $\eta$, the emission probability acquires an explicit dependence on the electron energy. Individual photon emissions then modify the probability of subsequent emissions through the electron recoil, giving rise to correlations in the photon-counting process. The second factorial cumulant $k_2$ characterizes the resulting departure from the Poissonian variance, whereas the mixed cumulants $q_1$ and $q_2$ describe correlations between the photon number and the electron energy.
The resulting system is formally analogous to that derived for nonlinear Compton scattering; the two regimes differ only in the recoil moments and in the approximations used to reduce the electron dynamics to a single energy variable.

\section{Numerical simulations}\label{sec:simulations}

To investigate the applicability and accuracy of the developed theoretical model, numerical solutions of the closed systems of moment equations are compared with
Monte Carlo (MC) simulations of photon emission by relativistic electrons interacting with prescribed electromagnetic fields.
In the nonlinear Compton scattering regime, the MC code described in Ref.~\cite{artemenko2023continuous} is employed. The code combines a relativistic particle-pushing scheme for integrating the equations of motion of charged particles in electromagnetic fields~\cite{higuera2017structure} with a stochastic radiation-reaction algorithm (see, e.g., Refs.~\cite{duclous2010monte,ridgers2014modelling,fedeli2022picsar}).
The emission probabilities are evaluated within the locally constant field approximation (LCFA), with the electron momentum updated following each photon emission event.

\begin{figure*}[!ht]
    \includegraphics[width=\linewidth]{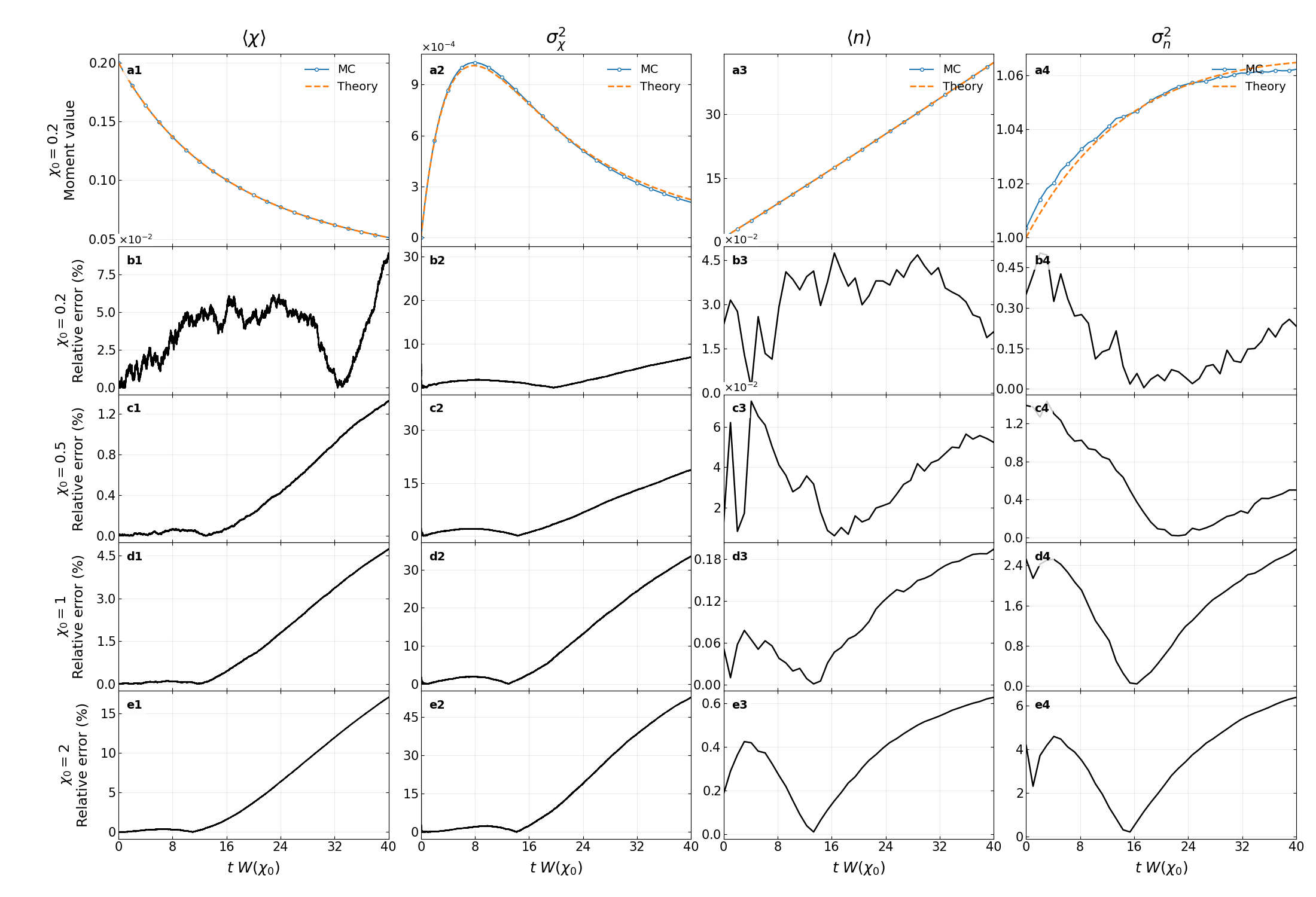}
    \caption{Time evolution of the electron ensemble and photon emission
statistics in a constant magnetic field; time is measured in units of $W_0^{-1}$ (Sec.~\ref{sec:on_lasers} with $2a_{\max}\to B$, $a_{cr}\to B_{cr}$). 
For $\chi_0=0.2$, panels (a1)--(a4) compare Monte Carlo results (blue solid curves with open circles) with theory (orange dashed curves). The evolution of $\mu$,  $\sigma_\chi^2$, $N$ and the Fano factor $\sigma_n^2/N$ is shown in panels (a1), (a2), (a3) and (a4), respectively. Rows (b)--(e) show the corresponding relative deviations between the MC simulations and the theoretical results, in percent, at $\chi_0=0.2$, $0.5$, $1.0$, and $2.0$, respectively. The theoretical values are linearly interpolated to the Monte Carlo sampling times. }
    \label{fig:averages_const}
\end{figure*}

In the linear Compton scattering regime, a cycle-averaged description of the electron--laser interaction is employed. Since the amplitude of the laser-induced transverse momentum oscillations is of the order of $a_0mc$, these oscillations are neglected when calculating the electron trajectories in the weak-field, ultrarelativistic limit. The electrons are therefore assumed to propagate along straight-line trajectories between successive scattering events, with their momenta modified by individual photon recoils. This approximation eliminates the necessity of resolving the rapid oscillations of the laser carrier while retaining the dependence of the emission probability on the local laser envelope.

The emission probability is evaluated using the polarized Klein--Nishina scattering kernel given by Eq.~\eqref{eq:linear_emission_rate_double} (its integral over angles is the total cross section~\eqref{eq:KN}), rather than the LCFA kernel employed in the nonlinear regime. Scattering events are generated using the optical-depth method. For each electron, a random optical depth
\begin{equation}
    \tau_{\mathrm{od}}=-\ln r,     \qquad r\in(0,1),
\end{equation}
is initialized, where $r$ is a uniformly distributed random number. The remaining optical depth decreases according to
\begin{equation}
    \frac{d\tau_{\mathrm{od}}}{dt}=-W(\mathbf{p},\mathbf{r},t),
\end{equation}
where the total emission probability rate is calculated as
\begin{equation}
    W(\mathbf{p},\mathbf{r},t)=     \int_0^1\frac{dW}{ds}\,ds
\end{equation}
using Eq.~\eqref{eq:linear_emission_rate_1}, with the local laser amplitude and collision geometry evaluated along the electron trajectory.
A scattering event occurs when the accumulated optical depth satisfies 
\begin{equation} 
    \int_{t_0}^{t_{\mathrm{em}}}  W(\mathbf{p},\mathbf{r}(t),t)\,dt=\tau_{\mathrm{od}},
\end{equation}
where $t_0$ is the initial time of the corresponding propagation interval and $t_{\mathrm{em}}$ is the scattering time.

For laser pulses with a transversely uniform field, the optical-depth integral between successive scattering events is evaluated using the integrated squared laser envelope. The time of the next scattering event is determined directly by inverting the accumulated optical depth. For focused laser pulses, the spatial
dependence of the emission probability is incorporated using a rejection procedure based on an upper bound of the local emission rate. This formulation eliminates the need for fixed-time-step integration of the optical depth and allows the temporal resolution of the statistical output to be chosen independently of scattering-event sampling.

At the instant of scattering, the variable $s$ is sampled from the normalized probability density
\begin{equation}
    p(s|\eta)=     \frac{1}{W}\frac{dW}{ds}.
\end{equation}
To account for the linear polarization of the incident laser field, the azimuthal scattering angle $\phi$ is subsequently sampled from the conditional probability
density
\begin{equation}
    p(\phi|s,\eta)= \frac{1-C(s,\eta)\cos(2\phi)}{2\pi},
    \label{eq:linear_conditional_azimuth}
\end{equation}
where
\begin{equation}
    C(s,\eta)=  \frac{4s(1-s)}{1+\eta s+(1+\eta s)^{-1}-4s(1-s)}.
\end{equation}
This expression follows directly from Eq.~\eqref{eq:linear_emission_rate_double} upon normalization with respect to the azimuthal angle.

The factorization of the joint angular probability density,
\begin{equation}
    p(s,\phi|\eta)=p(s|\eta)p(\phi|s,\eta),
\end{equation}
allows the scattering variables to be sampled sequentially, without constructing a multidimensional inverse cumulative probability table: a uniformly distributed trial azimuthal angle $\phi$ is accepted with probability
\begin{equation}
    P_{\mathrm{acc}}(\phi|s,\eta)=  \frac{1-C(s,\eta)\cos(2\phi)} {1+C(s,\eta)}.
\end{equation}
Since $0\leq C(s,\eta)\leq1$, the mean acceptance probability of this procedure is at least $1/2$.
The sampled scattering variables are transformed into the laboratory-frame photon propagation direction using the corresponding relativistic angular transformations. The photon energy is subsequently calculated using Eq.~\eqref{eq:linear_photon_energy_full}, retaining the actual collision geometry and photon emission direction. The intensity-dependent correction to the photon energy can be included or omitted, allowing the strictly linear scattering limit and the approximate finite-intensity kinematics to be investigated separately. In our simulations the intensity-dependent correction is included.

For strictly linear Compton scattering, the outgoing electron four-momentum is obtained from the conservation of four-momentum,
\begin{equation}
    p'^\mu=p^\mu+k_L^\mu-k_\gamma^\mu,
\end{equation}
or, equivalently, the electron three-momentum is updated according to
\begin{equation}
    \mathbf{p}'=  \mathbf{p}  +\frac{E_L}{c}\mathbf{n}_L -\frac{E_\gamma}{c}\mathbf{n}_\gamma,
\end{equation}
where $\mathbf{n}_L$ and $\mathbf{n}_\gamma$ are the unit vectors along the incident laser and scattered photon propagation directions, respectively. The outgoing electron Lorentz factor is determined from the relativistic energy--momentum relation,
\begin{equation}
    \gamma'=
    \sqrt{1+\frac{|\mathbf{p}'|^2}{m^2c^2}}.
\end{equation}

When the intensity-dependent correction to the photon kinematics is retained, the electron recoil is calculated using the cycle-averaged four-momentum defined in Eq.~\eqref{eq:linear_quasimomentum}. The outgoing quasimomentum is obtained from
\begin{equation}
    Q'^\mu=Q^\mu+k_L^\mu-k_\gamma^\mu,
\end{equation}
and subsequently transformed back to the electron four-momentum,
\begin{equation}
    p'^\mu=  Q'^\mu-  \frac{m^2c^2a_0^2}{4Q'^\nu k_{L,\nu}}k_L^\mu.
\end{equation}
This procedure preserves the outgoing electron mass-shell condition within the adopted first-harmonic kinematic model. Following each scattering event, the electron energy, propagation direction, Compton recoil parameter and emission probability rate are updated. A new random optical depth is generated, and the procedure is repeated until the electron leaves the laser pulse.

To numerically verify the reduced moment equations, transversely uniform laser pulses and initially co-located electrons are employed. This configuration minimizes additional correlations associated with the spatial distribution of the electron bunch and transverse variations of the laser intensity. The simulation also allows the use of extended electron bunches and focused laser pulses, for which the local emission probability generally depends on the individual electron trajectory.

The statistical quantities characterizing the electron-energy and photon-number distributions are calculated directly from the ensemble of simulated electron trajectories at prescribed laboratory-time intervals. The photon-number probability distribution is reconstructed as 
\begin{equation}
    P_n(t)=\frac{N_{e,n}(t)}{N_e},
\end{equation}
where $N_e$ is the total number of simulated electrons and $N_{e,n}(t)$ is the number of electrons that have emitted exactly $n$ photons by time $t$. The distribution is normalized according to Eq.~\eqref{Pn1}. The corresponding mean photon number and variance are calculated using Eqs.~\eqref{N} and \eqref{sigma_n}. The electron-energy moments and mixed electron-energy and photon-number cumulants are calculated using the corresponding ensemble averages over the simulated
electrons.

\begin{figure*}[!ht]
    \includegraphics[width=\linewidth]{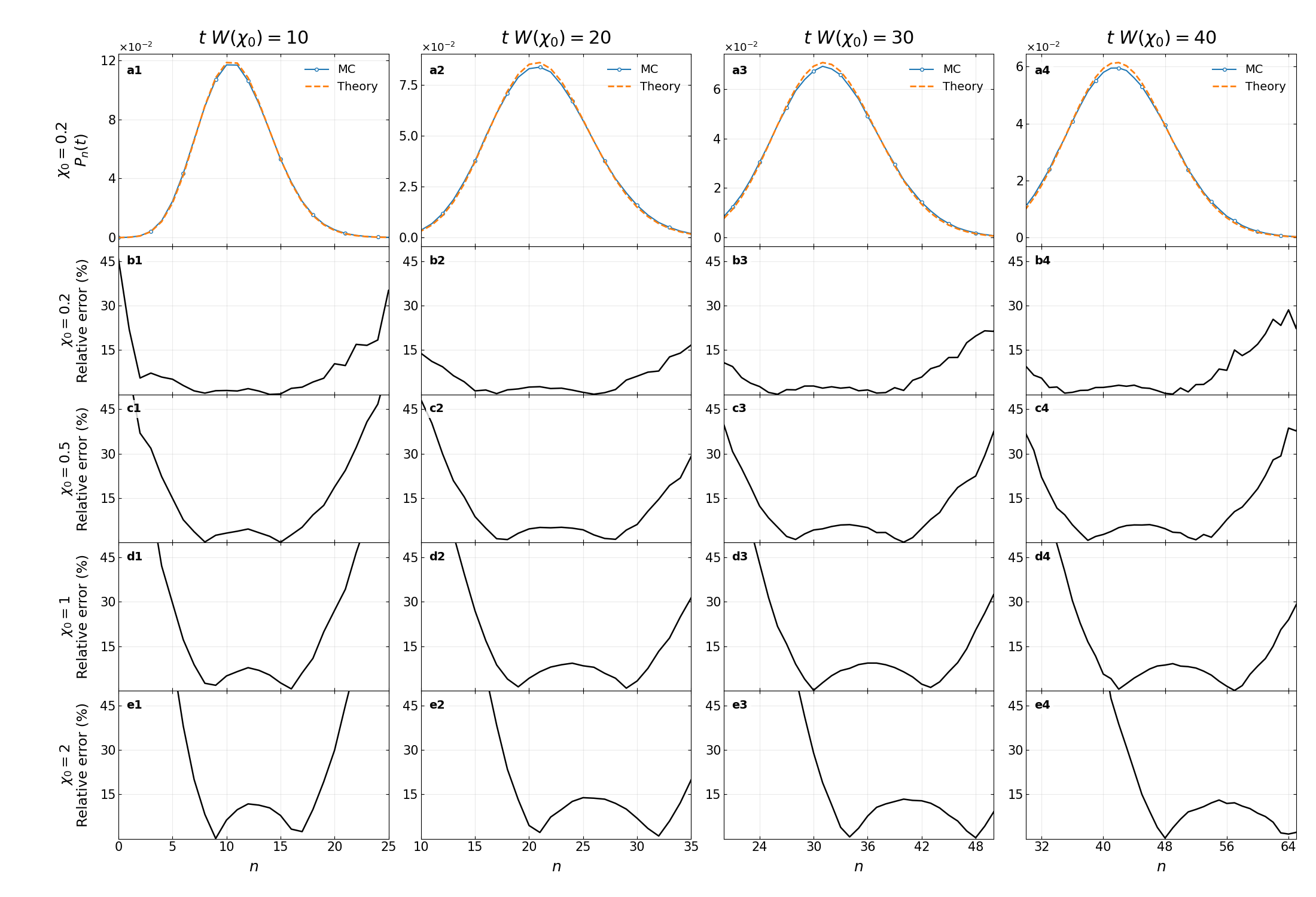}
    \caption{The photon-count distributions for electrons radiating in a
constant magnetic field. Here $P_n(t)$ is the probability that an
electron has emitted exactly $n$ photons by time $t$. Panels
(a1)--(a4) compare the Monte Carlo distributions (blue solid curves
with open circles) with the quantum-corrected Poisson approximation given by
Eq.~\eqref{eq:poisson_with_correction} (orange dashed curves) for
$\chi_0=0.2$ at $t=10$, $20$, $30$, and $40$, respectively.
Rows (b)--(e) show the relative
difference $|P_n^{\mathrm{MC}}(t)-P_n^{\mathrm{th}}(t)|
/|P_n^{\mathrm{th}}(t)|$ in percent for $\chi_0=0.2$, $0.5$, $1.0$,
and $2.0$, respectively. Each column corresponds to the same time and
photon-count range across all rows. The values above $50\%$ lie outside the displayed range.}
    \label{fig:distrib_const}
\end{figure*}

The resulting temporal evolution of the statistical quantities is compared with the numerical solutions of the closed systems of moment equations. The relative
deviation between the MC simulations and theoretical results for a  quantity $X$ is defined as
\begin{equation}
\delta_X(t)= \frac{ |X_{\mathrm{MC}}(t)-X_{\mathrm{th}}(t)|}{|X_{\mathrm{th}}(t)| }\times 100\%.
    \label{Xx}
\end{equation}
Particular attention should be paid to the statistical uncertainty of the second factorial cumulant $k_2$, since it is obtained from the difference between the photon-number variance and its mean. In regimes where the photon-number statistics are close to Poissonian, the magnitude of this cumulant may be substantially smaller than the statistical fluctuations associated with a finite number of simulated electron trajectories.

\begin{figure*}[!ht]
    \includegraphics[width=\linewidth]{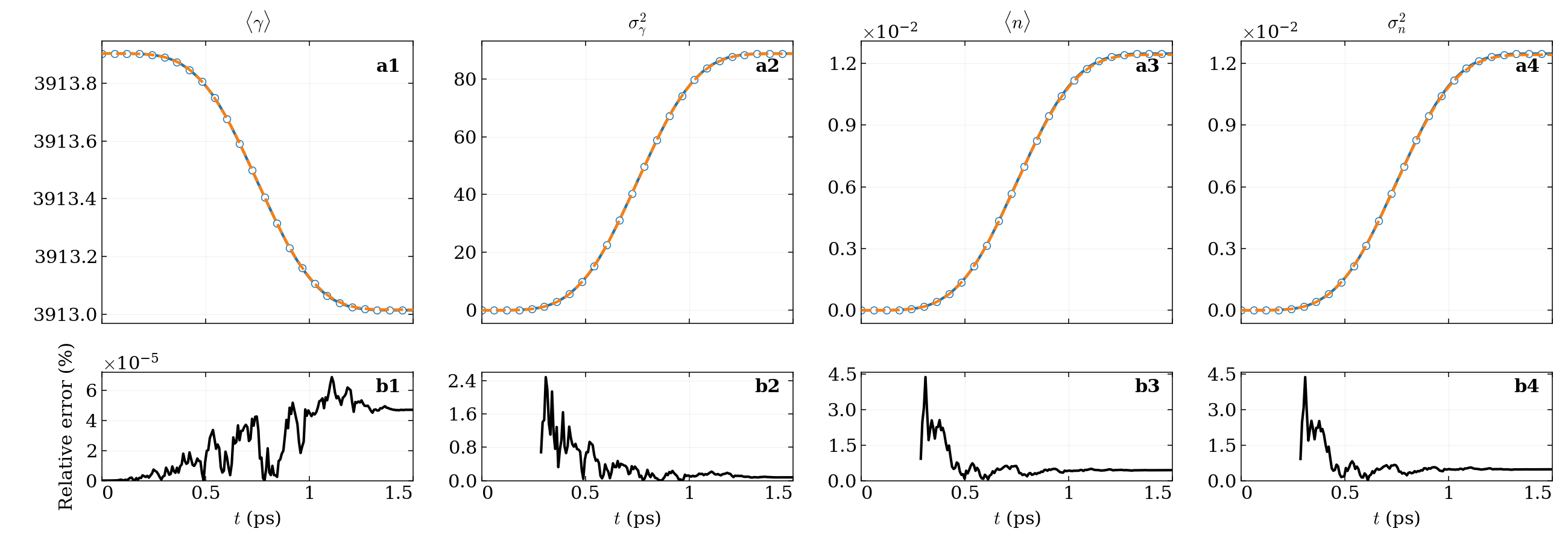}
    \caption{Numerical solutions of the moment equations (dashed orange curves) versus Monte Carlo simulations (solid blue curves with open circles) in the linear Compton scattering regime for a head-on collision of an initially monoenergetic electron beam with a linearly polarized laser pulse. The initial electron energy is $\varepsilon_0=2\,\mathrm{GeV}$ ($\gamma_0\simeq3913.9$), the peak normalized laser amplitude is $a_0=0.05$, and the laser wavelength is $\lambda_L=1\,\mu\mathrm{m}$. The laser pulse has a $\cos^2$ envelope with a full duration of $3\,\mathrm{ps}$ at a fixed point in space. The upper panels show the temporal evolution of $\langle\gamma\rangle$ (a1), $\sigma_\gamma^2$ (a2), $\langle n \rangle$ (a3) and $\sigma_n^2=\langle n\rangle+k_2$ (a4). The lower panels (b1)--(b4) show the corresponding relative deviations between the Monte Carlo and theoretical results.
Relative deviations for initially vanishing moments are shown
only after $\langle n\rangle_{\mathrm{th}}$ reaches $1\%$
of its final value.}
    \label{fig:linear_compton}
\end{figure*}

The comparison between theory and MC simulations for electrons radiating in a constant magnetic field (Figs.~\ref{fig:averages_const} and~\ref{fig:distrib_const}) shows that the accuracy of the moment approximation depends strongly on the initial quantum parameter $\chi_0$. The relative deviation $\delta_X$ of Eq.~\eqref{Xx} is shown for $X = \mu$, $\sigma^2_\chi$, $\langle n \rangle$ and $\sigma^2_n$.
For $\chi_0=0.2$, good agreement is observed for all
statistical quantities considered. As $\chi_0$ increases, the discrepancies become more pronounced, particularly for the electron-energy variance $\sigma_\chi^2$, for which the relative deviation reaches approximately $50\%$ at $\chi_0=2$. In contrast, the mean photon number is reproduced with a relative
deviation below $1\%$ throughout the investigated parameter range. The increasing discrepancies at larger $\chi_0$ are consistent with the growing importance of higher-order moments neglected in the closure, as individual photon emissions can result in substantial electron recoil. The photon-number distributions in Fig.~\ref{fig:distrib_const} further demonstrate that the corrected Poisson approximation [Eq.~\eqref{eq:poisson_with_correction}] reproduces the central
part of the distribution more accurately than its tails. This indicates that the first two photon-number cumulants provide an adequate description of the principal statistical properties of the emission process, whereas an accurate description of rare emission histories may require higher-order factorial cumulants and better sampling statistics.

\begin{figure*}[!ht]
    \includegraphics[width=\linewidth]{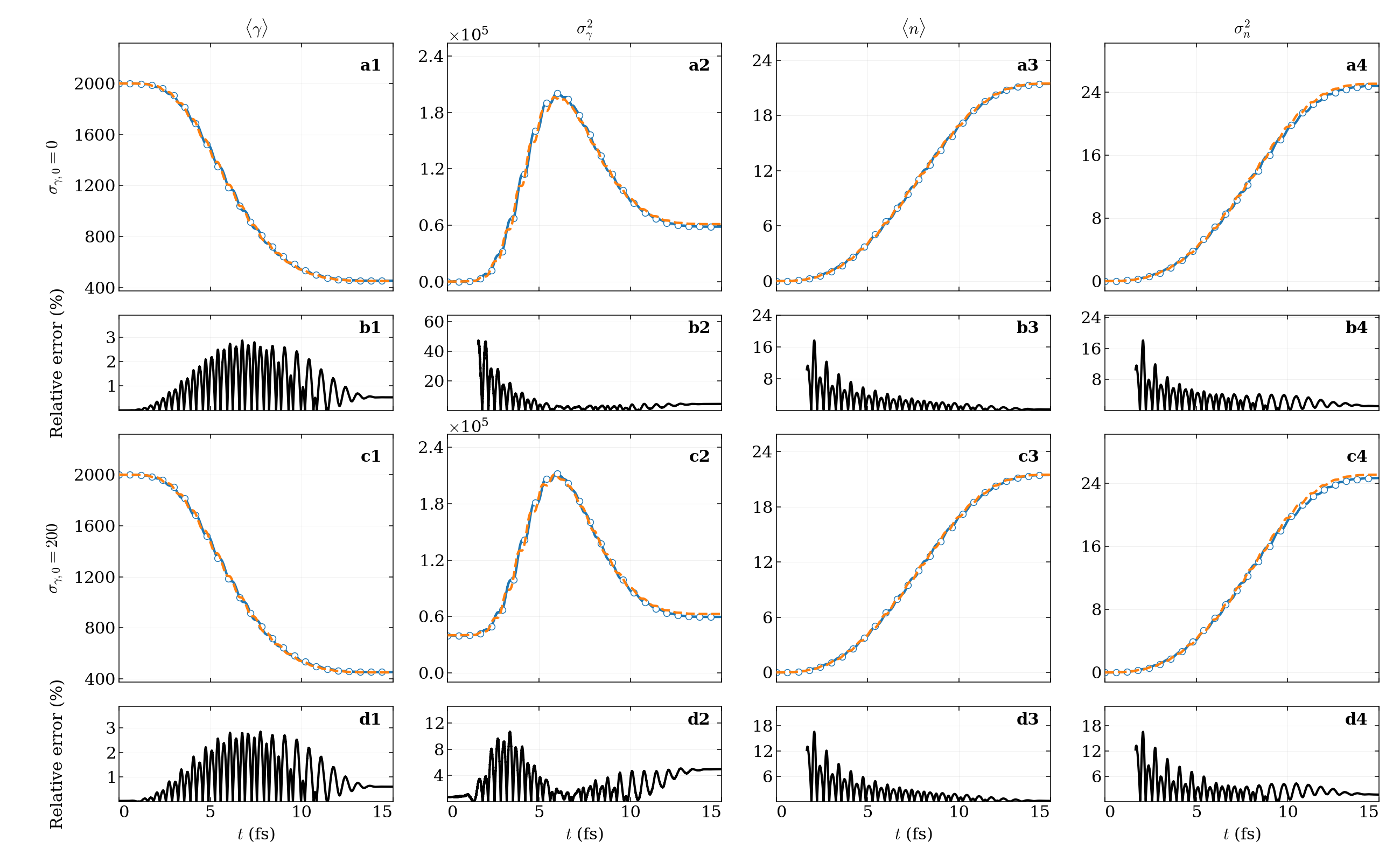}
\caption{Monte Carlo simulations (solid blue curves with open circles, $10^5$ electrons) versus numerical solutions of the moment equations (dashed orange curves) in the strongly nonlinear Compton scattering regime for a head-on collision of an electron beam with an intense, linearly polarized laser pulse. The initial mean electron Lorentz factor is $\gamma_0=2000$, the peak normalized laser amplitude is $a_0=106.85$, and the laser wavelength is $\lambda_L=0.8\,\mu\mathrm{m}$. The laser pulse has a $\cos^2$ field envelope with a full duration of $30\,\mathrm{fs}$ at a fixed point in space, corresponding to an electron--laser interaction time of
approximately $15\,\mathrm{fs}$. Rows (a) and (b) correspond to an initially monoenergetic electron beam ($\sigma_{\gamma,0}=0$), whereas rows (c) and (d) correspond to an electron beam with an initial Gaussian energy distribution and a relative standard deviation of $\sigma_{\gamma,0}/\gamma_0=0.1$.
Panels (a1)--(a4) and (c1)--(c4) show the temporal evolution of the mean electron Lorentz factor $\langle\gamma\rangle$, its variance $\sigma_\gamma^2$, the mean number of emitted photons per electron $\langle n\rangle$, and the photon-number
variance $\sigma_n^2$, respectively. The corresponding absolute relative deviations between the Monte Carlo simulations and theoretical results, expressed in percent, are shown in panels (b1)--(b4) and (d1)--(d4).
}
    \label{fig:nonlinear_compton}
\end{figure*}

The results for electron--laser interactions in the nonlinear and linear Compton scattering regimes are presented in Figs.~\ref{fig:nonlinear_compton} and~\ref{fig:linear_compton}, respectively. In the nonlinear case the peak value of the quantum parameter at the start of the interaction is $\chi_0\simeq1.3$. In the nonlinear regime, despite the substantial radiative energy loss amounting to approximately
$77\%$ of the initial electron energy, the moment equations reproduce both the mean electron energy and the nonmonotonic evolution of its variance with good accuracy. The oscillatory structure of the relative deviations is associated
with the carrier-resolved nature of the interaction, while the larger relative deviations at the beginning of the interaction occur when the accumulated statistical quantities remain small. The nonmonotonic evolution of $\sigma_\gamma^2$ reflects the competition between stochastic broadening due to discrete photon emission and radiative narrowing of the electron energy distribution \cite{blackburn2024analytical}. The second factorial cumulant $k_2$ characterizes deviations of the photon-number distribution from Poissonian statistics, with positive and negative values corresponding to super-Poissonian and sub-Poissonian statistics, respectively, in the sense of the photon-number variance. In the nonlinear case considered here $\sigma_n^2>\langle n\rangle$ at the end of the interaction, i.e., the statistics are super-Poissonian. 
Despite the different initial energy spreads, both electron ensembles exhibit a similar evolution of the mean energy and photon-number moments. The difference between their energy variances decreases substantially during the interaction as a consequence of radiative narrowing of the electron energy distributions.

In the linear regime the radiative energy loss is much weaker. In contrast to the nonlinear regime, it is accompanied by a monotonic increase of the electron-energy variance driven by stochastic photon emission, and the near equality of $\sigma_n^2$ and $\langle n\rangle$ indicates photon-number statistics close to Poissonian. At the end of the interaction, the relative deviations of the electron-energy variance, the mean photon number and the photon-number variance all remain below $0.5\%$. The small magnitude of $k_2$ in this regime makes its direct numerical verification considerably more sensitive to statistical fluctuations in the MC simulations.

Overall, the results demonstrate that the moment formalism provides an accurate reduced description of the electron energy and of the photon emission statistics in both Compton scattering regimes for the laser parameters considered, while the constant-field calculations reveal the limitations of the closure at larger quantum parameters.

\begin{figure}[!ht]
    \includegraphics[width=\columnwidth]{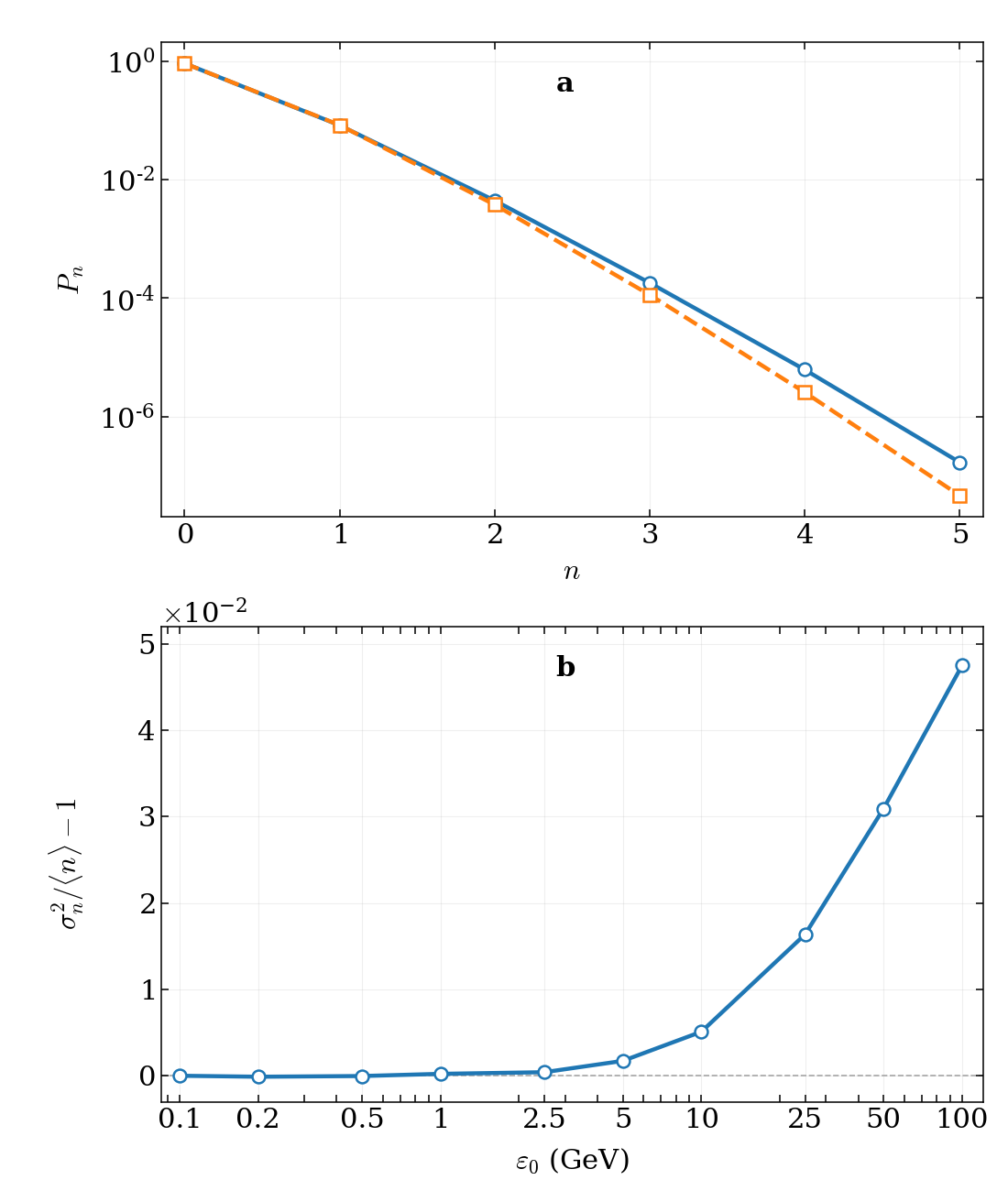}
\caption{Deviations from Poissonian photon-number statistics in the linear Compton scattering regime for head-on collisions of initially monoenergetic, spatially point-like electron beams with linearly polarized laser pulses. (a) Photon-number distribution $P_n$ after the interaction for an initial electron energy of $\varepsilon_0=100\,\mathrm{GeV}$, a peak normalized laser amplitude of $a_0=0.2$, and a laser wavelength of $\lambda_L=1\,\mu\mathrm{m}$, corresponding to an initial recoil parameter of $\eta_0\simeq1.8993$. The laser pulse has a $\cos^2$ field envelope with a full duration of $3\,\mathrm{ps}$. The solid blue curve with open circles represents the MC results, while the dashed orange curve with open squares represents the Poisson distribution calculated using the theoretical mean photon number $N_{\mathrm{th}}\simeq0.09075$.  (b) Deviation of the photon-number variance-to-mean ratio from the Poisson value, $\sigma_n^2/\langle n\rangle-1=k_2/\langle n\rangle$,
as a function of the initial electron energy $\varepsilon_0$. The laser pulse has a rectangular envelope, normalized amplitude $a_0=0.2$, and full duration of $3\,\mathrm{ps}$. The solid blue curve with open circles represents the MC results, and the horizontal dashed line corresponds to the Poisson limit. }
    \label{fig:stat}
\end{figure}

To investigate the conditions under which photon-number statistics deviate from the Poisson distribution in the linear Compton scattering regime, we consider an interaction with a sufficiently large recoil parameter, $\eta_0\simeq1.8993$, while maintaining a relatively small laser amplitude, $a_0=0.2$. For a head-on collision with a laser wavelength of $1\,\mu\mathrm{m}$, the condition $\eta_0\sim1$ is reached at an electron energy of approximately $53\,\mathrm{GeV}$, indicating the energy scale at which quantum recoil becomes substantial. For the parameters considered in Fig.~\ref{fig:stat}(a), integration of the emission probability rate given by  Eq.~\eqref{eq:linear_emission_rate_1} over the laser  envelope, assuming a constant electron energy, yields a mean photon number of $N_{\mathrm{th}}\simeq0.09075$, compared with $N_{\mathrm{MC}}\simeq0.09156$ obtained from the MC simulation. Despite the relative difference of less than $1\%$ in the mean photon number, the probabilities of emitting two and three photons exceed the corresponding Poisson predictions by approximately
$18\%$ and $59\%$, respectively. Part of these excesses (about $2\%$ and $3\%$, respectively) stems from the small difference between $N_{\mathrm{th}}$ and $N_{\mathrm{MC}}$ used in the Poisson reference; the Charlier-corrected distribution~\eqref{Pn} with $N=N_{\mathrm{MC}}$ and the MC value of $k_2$ gives excesses of about $16\%$ and $53\%$, the remainder being due to higher-order factorial cumulants. The positive second factorial cumulant $k_2\simeq1.63\times10^{-3}$ and the Fano factor $\sigma_n^2/N\simeq1.0178$ indicate super-Poissonian photon-number statistics. The small-$N$ estimate~\eqref{k2_smallN} gives $k_2/N^2\simeq0.20$, in good agreement with the MC value $k_2/N_{\mathrm{MC}}^2\simeq0.194$, whereas its second-order (closure) approximation gives $k_2/N^2\simeq0.18$, i.e., it underestimates $k_2$ by about $10\%$ because a photon carries on average about one third of the electron energy at $\eta_0\simeq1.9$.  This behavior arises from the energy dependence of the Klein--Nishina emission rate: electron recoil reduces the parameter $\eta$, thereby increasing the probability of subsequent scattering events. Thus, appreciable deviations from Poissonian statistics can
occur even in the linear scattering regime and at low mean photon multiplicities, provided that individual photon emission events are accompanied by sufficiently large electron recoil.

To further investigate the emergence of non-Poissonian
photon-number statistics in the linear Compton  scattering regime, a series of MC simulations was performed for initial electron energies ranging from $0.1$ to $100\,\mathrm{GeV}$, with the remaining interaction parameters held fixed. As shown in Fig.~\ref{fig:stat}(b), the photon-number statistics remain close to Poissonian at electron energies below several GeV, whereas a systematic increase in the quantity $k_2/\langle n\rangle$ is observed at higher energies. The deviation from the Poisson value reaches approximately $0.51\%$, $1.64\%$, $3.09\%$, and $4.75\%$ at initial
electron energies of $10$, $25$, $50$, and $100\,\mathrm{GeV}$, respectively. This behavior is consistent with the increasing importance of quantum recoil and the resulting modification of the
emission probability following individual scattering events. The results indicate a gradual transition towards super-Poissonian photon-number statistics rather than a sharp threshold in the initial electron energy. Note also that, in accordance with Eq.~\eqref{k2_smallN}, $k_2/\langle n\rangle$ scales with the mean photon number: the value $4.75\%$ at $100\,\mathrm{GeV}$ for the rectangular pulse of Fig.~\ref{fig:stat}(b) exceeds the value $1.78\%$ for the $\cos^2$ pulse of Fig.~\ref{fig:stat}(a) by the ratio of their mean photon numbers, $8/3$.

\section{Discussion and conclusions}\label{sec:conclusion}

We have extended the deterministic model of radiation reaction to include photon statistics. Starting from the kinetic equation for the electron distribution decomposed into the fractions $f_n$ of electrons that have emitted exactly $n$ photons, we obtained the closed system of six ordinary differential equations~\eqref{m1}--\eqref{m4} for the mean electron energy $\mu$, the energy spread $\sigma_\chi^2$, the mean photon number $N$, the second factorial cumulant $k_2$ and the mixed cumulants $q_1$ and $q_2$. The first two equations reproduce the known quantum-corrected moment equations; the remaining four are new and give the photon-number statistics, including the leading departure from the Poisson law in the form of the Charlier expansion~\eqref{Pn}. The system retains the same form for a constant magnetic field and for linear Compton scattering, and becomes non-autonomous for nonlinear Compton scattering in a laser pulse through the substitution $M_n^{(k)} \to a^{k+1-n}M_n^{(k)}(a\overline{\mu})$.

In Ref.~\cite{artemenko2025statistical} the corrections to the Poisson distribution were obtained perturbatively for short interaction times at $\chi \ll 1$. The present formulation is not restricted to small $t$: the cumulants are propagated by the ODE system, and the perturbative result is recovered in the limit $t \ll 1$ (Appendix~\ref{sec:appendix_2}). We emphasize that the Kramers--Moyal series is not truncated in the derivation---all terms with $k \ge 3$ drop out of the moment equations identically---so that the only approximation is the closure of the cumulant hierarchy. This is reflected in the numerical tests: $N$ is reproduced to better than $1\%$ over the whole range $\chi_0 \le 2$, whereas $\sigma_\chi^2$ and $k_2$, which are controlled by the discarded higher-order correlations, lose accuracy as $\chi_0$ grows. Note that the relative error of the Fano factor understates the error of $k_2$ itself, since the Fano factor is dominated by its Poisson value of unity.

Three conditions delimit the validity of the results obtained for a laser field. The first concerns the choice of the state variable. For a plane wave, the quantity conserved by the Lorentz force is the light-front momentum
\begin{equation}
u_+ = \gamma - \frac{\mathbf{n}_L \cdot \mathbf{p}}{mc} \propto k_L^\mu p_\mu,
\label{uplus}
\end{equation}
which photon emission reduces by the factor $1-\xi$, the emission being collinear with the electron momentum to within $1/\gamma$. Furthermore, since $-\left(F^{\mu\nu}p_\nu\right)^2 \propto E_L^2(\varphi) \left(k_L^\mu p_\mu\right)^2$ for a plane wave, the quantum parameter
\begin{equation}
\chi = \frac{a_0(\varphi)\, u_+}{a_{cr}}
\label{chi_uplus}
\end{equation}
depends on the electron only through $u_+$, and not on its transverse momentum. Hence $\overline{\chi} = a_{\max}u_+/a_{cr}$ is the exact state variable of the kinetic equation, while definition~\eqref{chibar} is its $\gamma \gg a_0$ limit: the exact relation $\gamma = \left[u_+ + (1+a_\perp^2)/u_+\right]/2$ also contains the quiver contribution, where $a_\perp(\varphi)$ is the normalized transverse vector potential, so that the use of $\varepsilon$ introduces a relative error of order $a_0^2/\gamma^2$. When the electron state is described in terms of $u_+$, the assumption that it changes only through radiation becomes exact rather than approximate \cite{shekhanov2026relativistic}.

The second condition concerns the transverse dynamics. The reduction to a single energy variable assumes a plane wave. In a focused pulse the field amplitude varies over the transverse excursion of the electron and the ponderomotive force drives a transverse drift, so that the local amplitude becomes trajectory-dependent and introduces correlations that a single moment hierarchy does not capture. In addition, each emission shifts the transverse canonical momentum, $p_\perp/mc = a_\perp(\varphi) - \sum_i \xi_i a_\perp(\varphi_i)$, which is the origin of the radiative growth of the beam divergence; in the present description it enters only through the small term $(1+p_\perp^2)/u_+^2$.

The third condition concerns phase slippage. The electron samples the field at the laser phase $\varphi$ along its own trajectory, and for a plane wave
\begin{equation}
\frac{d\varphi}{dt} = \omega_L \left(1 - \frac{\mathbf{n}_L \cdot \mathbf{v}}{c}\right) = \frac{2\omega_L}{1 + \left(1+a_\perp^2\right)/u_+^2}.
\label{slippage}
\end{equation}
The phase therefore advances more slowly than the head-on value $2\omega_L$, and the slowing increases as the electron loses $u_+$ to radiation. If $\varphi$ is taken as the evolution variable, the entire effect reduces to the Jacobian $dt/d\varphi$ multiplying the right-hand sides of Eqs.~\eqref{ml1}--\eqref{ml4}. The relative correction $\left(1+a_0^2\right)/u_+^2 \simeq \left(a_0^2/a_{cr}\chi\right)^2$ is small for the parameters of Fig.~\ref{fig:nonlinear_compton} (below about $1.5\%$ even at the end of the interaction, where $\gamma\simeq450$), but it scales as $a_0^4$ and grows as $\chi^{-2}$ during the interaction, so that it has to be retained at higher intensities or for strong depletion. Since it depends on $u_+$, it differs from electron to electron and hence correlates the photon number with the electron energy; it may therefore be expected to affect $k_2$ more strongly than the mean quantities, which deserves a separate study.

When the mean number of the photons emitted per beam electron is small, it is convenient to work directly with the distribution function of the electron fractions $f_n(\chi,t)$~\cite{zhang2023quantum, artemenko2025statistical}. The moment $\mu_n$, which is the normalized mean energy of the electrons emitted exactly $n$ photons, can be introduced~\cite{artemenko2023continuous}
\begin{equation}
\mu_n(t) = \frac{1}{P_n(t)} \int_0^\infty \chi f_n(\chi,t) d\chi.
\end{equation}
Moreover, the distribution function of non-emitting electrons $f_0$ and the distribution function of the electrons emitted exactly one photon $f_1$ can be calculated directly from the kinetic equation for $f_n$ without any approximations~\cite{artemenko2023continuous}.
This approach can be used to calculate the energy evolution of the relativistic electron beam radiating in the magnetic field~\cite{zhang2023quantum,artemenko2023continuous}
\begin{equation}
\mu(t) = \sum_{n=0}^\infty P_n(t) \mu_n (t).
\end{equation}
The use of photon statistics to construct the electron distribution following an interaction with a laser pulse will be discussed in greater detail elsewhere. The master equations~\eqref{m1}--\eqref{m4} agree with the results obtained by this approach in the classical limit $\chi \to 0$ and for short-term interaction (see Appendix~B).

Finally, the decomposition into the fractions $f_n$ is what makes the non-monotonic structure of the electron distribution function accessible. When $N$ is of order unity, the fractions are well separated in energy and the distribution develops the peaked structure observed in short-pulse interactions~\cite{zhang2023quantum,artemenko2023continuous}. The moment system supplies $P_n(t)$ through Eq.~\eqref{Pn} at a computational cost far below that of a full Monte Carlo simulation; the mean energy $\mu_n(t)$ of each fraction requires, in addition, the fraction-resolved approach of Refs.~\cite{zhang2023quantum,artemenko2023continuous}. The same quantities are also observables of a Compton radiation source: the photon yield per electron, its variance and the Fano factor determine the shot-to-shot stability of the source, and the corrections to the Poisson law become appreciable whenever the recoil in an individual emission is large---as in Fig.~\ref{fig:stat}, where $P_2$ and $P_3$ exceed the Poisson values by $18\%$ and $59\%$ at a mean photon number of only $0.09$.

\acknowledgments
This research was supported in part by the Russian Science Foundation (Grant No. 25-12-00336) and by National Center for Physics and Mathematics, direction 6 (linear Compton scattering).

\appendix
\section{Master equations for a magnetic field}
\label{sec:appendix_1}

The truncated kinetic equation for the electron fractions can be derived from Eq.~\eqref{kef2}
\begin{eqnarray}
\frac{\partial f_{n}(\chi,t)}{\partial t} 
\nonumber
& = & \frac{d}{d\chi}\left[M_1(\chi)f_{n-1}(\chi,t)\right] 
\\
&+& \frac{1}{2}\frac{d^2}{d\chi^2}\left[M_2(\chi)f_{n-1}(\chi,t)\right] 
\nonumber
\\
&+& M_0(\chi)\left[f_{n-1}(\chi,t)-f_{n}(\chi,t)\right],
\label{kefa}
\end{eqnarray}
Multiplying this equation by $\chi$, integrating by parts over $\chi$ and summing over $n$, one obtains the equation for $\mu$,
\begin{eqnarray}
\frac{d \mu}{d t} & = & \frac{d \left\langle \chi \right\rangle}{dt}  = \sum_{n=0}^{\infty} \int_{0}^{\infty}\chi\frac{df_n(\chi,t)}{dt}d\chi 
\nonumber
\\
&=& -\sum_{n=0}^{\infty} \int_{0}^{\infty} M_{1}(\chi)f(\chi,t)d\chi =-\left\langle M_{1}\right\rangle ,
\end{eqnarray}
where we have used $f_n(\chi,t) \to 0$ as $\chi \to \infty$ and $M_1(0) = M_2(0) = 0$.

In the same way, the equations for $\sigma_\chi^2$, $N$, $\left\langle n \chi   \right\rangle$ and $\left\langle n \chi^2   \right\rangle$  can be derived:
\begin{eqnarray}
\frac{d \sigma_\chi^2}{dt} & = & 
\frac{d\left\langle \delta_\chi^{2}\right\rangle }{dt} =
 \left\langle  M_2 - 2 \delta_\chi M_1 \right\rangle,
\\
\frac{d N}{dt} & = & \frac{d \left\langle n \right\rangle}{dt}  = \left\langle M_0  \right\rangle,
\\
\frac{d \sigma_N^2}{dt} & = & 
\left\langle  \left(2\delta_n +1 \right) M_0  \right\rangle,
\\
\frac{d\left\langle n \chi \right\rangle }{dt} & = & \left\langle \chi M_0 - (n+1) M_1 \right\rangle,
\label{nchi}
\\
\frac{d\left\langle n \chi^2 \right\rangle }{dt} & = & \left\langle \chi^2  M_0 + (n+1)\left( M_2  - 2 \chi M_1  \right) \right\rangle
\label{nchi2}
\end{eqnarray}
where $M_i = M_i(\chi)$, $\delta_\chi = \chi - \mu$ and $\delta_n = n - N$ are the deviations of $\chi $ and $n$ around their mean values, respectively. 
The system of moment equations takes the following form
\begin{align}
    \frac{d\mu}{dt} &=-\langle M_1\rangle,
    \label{m-cov1}
    \\
    \frac{d\sigma^2_\chi}{dt}     &=\langle M_2\rangle     -2\operatorname{Cov}(\delta_\chi,M_1),
    \\
    \frac{dN}{dt}     &=\langle M_0\rangle,
    \\
    \frac{dk_2}{dt}     &=2\operatorname{Cov}(n,M_0),
    \\
    \frac{dq_1}{dt}    &=   \operatorname{Cov}(\chi,M_0)  -\operatorname{Cov}(n,M_1)  -\langle M_1\rangle,
     \\
    \frac{dq_2}{dt}  &= \operatorname{Cov}(\delta_\chi^2,M_0) -2\operatorname{Cov} (n,\delta_\chi M_1) +\operatorname{Cov}(n,M_2)
    \nonumber
    \\
    &  +2\langle M_1\rangle q_1  +\langle M_2\rangle -2\langle\delta_\chi M_1\rangle ,
    \label{m-cov5}
\end{align}
where $\operatorname{Cov}(A,B)=\langle AB\rangle-\langle A\rangle\langle B\rangle$ and $k_2 = \sigma_N^2 - N$ is the second factorial cumulant~\cite{johnson2005univariate,kambly2011factorial}.  The mixed cumulants $q_1$ and $q_2$ characterize correlations between the number of emitted photons and the electron energy:
\begin{equation}
    q_1=\operatorname{Cov}(n,\delta_\chi),
    \qquad
    q_2=\operatorname{Cov}(n,\delta_\chi^2).
\end{equation}
Equations~\eqref{m-cov1}--\eqref{m-cov5} are exact. They have been written here from the truncated kinetic equation~\eqref{kefa}, but in fact they also follow from the full Kramers--Moyal series~\eqref{kef2}: integration by parts gives $\int_0^\infty \chi^j\, d^k[M_k f]/d\chi^k \, d\chi = 0$ for every $k>j$, so all terms with $k \ge 3$ drop out of the equations for $\mu$, $\sigma_\chi^2$, $N$, $k_2$, $q_1$ and $q_2$ identically. The same equations also follow directly from the integral collision operator in Eq.~\eqref{eq:full_boltzmann_equation}, without any expansion. The system is not closed, however, since the averages on the right-hand sides depend on the full joint distribution $f_n(\chi,t)$.

Following Ref.~\cite{niel2018quantum}, the recoil moments are expanded about the mean electron energy $\mu$ to second order in $\delta_\chi$,
\begin{equation}
    M_i(\chi)  = M_i (\mu) + \dot{M}_i (\mu) \delta_\chi + \frac{1}{2} \ddot{M}_i (\mu) \delta_\chi^2
    + \ldots,
    \label{expan}
\end{equation}
where dots denote derivatives of the recoil moments with respect to $\chi$. This approximation is accurate if $\delta_\chi$ is not large. Expanding the right-hand sides of Eqs.~\eqref{m-cov1}--\eqref{m-cov5}, averaging them and neglecting $\langle\delta_\chi^3\rangle$, $\langle\delta_\chi^4\rangle-3\sigma_\chi^4$ and $\operatorname{Cov}(n,\delta_\chi^3)$, one obtains the closed system
\begin{align}
&\frac{d\mu}{dt}  =  -M_{1}-\frac{1}{2}\sigma_\chi^2 \ddot{M}_{1},
\label{ma1}
\\
&\frac{d \sigma_\chi^2}{dt}  =  M_2 + \left( \frac{\ddot{M}_{2}}{2} - 2\dot{M}_1 \right)\sigma_\chi^2 ,
\\
&\frac{d N}{dt}  =  M_{0}+\frac{1}{2}\sigma_\chi^2 \ddot{M}_{0},
\\
&\frac{d k_2}{dt}  =  2\dot{M}_0 q_1 + \ddot{M}_0 q_2,
\\
&\frac{dq_{1}}{dt}  =   \sigma_\chi^2  \dot{M}_{0} -M_{1} -\dot{M}_{1} q_{1} - \frac{1}{2} \ddot{M}_{1} \left(q_2 + \sigma_\chi^2 \right),
\\
&\frac{dq_2}{dt}  =  M_{2} + \dot{M}_2 q_{1} + \left( \frac{\ddot{M}_{2}}{2} - 2\dot{M}_1 \right) \left(q_2+\sigma_\chi^2\right) + \ddot{M}_1 \sigma_\chi^2 q_1 ,
 \label{ma4}
\end{align}
where $M_i = M_i(\mu)$. These equations form a closed system for the first two energy moments and the first two photon-number moments of the electron distribution function. The last term in the equation for $q_2$ arises from $2\langle M_1\rangle q_1$ in Eq.~\eqref{m-cov5}, with $\langle M_1\rangle$ expanded to the same order as in the equation for $\mu$. 
Retaining further terms in the expansion~\eqref{expan} does not necessarily increase the accuracy, since truncations of the cumulant hierarchy at higher order may fail to preserve the positivity of the variance.

\section{Short-term dynamics }
\label{sec:appendix_2}

To estimate radiative losses for an electron beam moving in a external electromagnetic field, the semiclassical model~\cite{poder2018experimental} or the continuous radiative losses (CRL) model~\cite{artemenko2023continuous} is often used. It assumes that the energy losses rate is equal to the power radiated $d\langle \varepsilon_{CRL} \rangle/ dt = - P_{rad}$. In the normalized units used for master equations~\eqref{ml1}--\eqref{ml4}, this can be expressed as follows:
\begin{equation}
\frac{d \mu_{CRL}}{d\tau} = - M_1\left(\mu_{CRL} \right),
\end{equation}
where $\tau = W_0 t$. Consider a constant homogeneous magnetic field, so that $a(\tau)=1$ and $\overline{\mu} = \mu$. The deviation of the CRL model from the more accurate model defined by Eqs.~\eqref{ml1}--\eqref{ml4} is given by the second term on the right-hand side of Eq.~\eqref{ml1} 
\begin{equation}
\Delta \mu = \mu_{CRL} - \mu = \int \frac{1}{2} \sigma_\chi^2 \ddot{M}_1 \; d\tau.
\end{equation}

The master equations can be integrated in the limit $\tau \ll 1$ and $\chi \ll 1$,
\begin{eqnarray}
\mu & \simeq & \chi_0 - M_1 \tau ,
\label{c1}
\\
\sigma_\chi^2 & \simeq & M_2 \tau ,
\label{c2}
\\
 N & \simeq & M_0 \tau \left[1 - \frac{\dot{M}_0 M_1}{2 M_0}  \tau  \right],
\label{c3}
\\
k_2 & \simeq & - \dot{M}_0 M_1 \tau^2,
\label{c4}
\end{eqnarray}
where $\chi_0 = \chi(\tau=0)$ and $M_n = M_n (\chi_0)$.  In the classical limit the following asymptotics for the recoil moments can be used
\begin{eqnarray}
M_0(\chi) &=& 1- \frac{8}{5\sqrt{3}} \chi + O \left( \chi^2 \right),
\label{mas0}
\\
M_1(\chi) &=& \frac{4}{5\sqrt{3}} \chi^2 + O \left( \chi^3 \right),
\label{mas1}
\\
M_2(\chi) &=& \frac{11}{12} \chi^4 + O \left( \chi^5 \right).
\label{mas2}
\end{eqnarray}
It follows from Eqs.~\eqref{c1}--\eqref{mas2} that the deviation is 
\begin{equation}
\Delta \mu \simeq \frac{11}{30\sqrt{3}} \chi_0^4 \tau^2.
\end{equation}
Formally the deviation is small ($\Delta \mu \ll \mu \simeq \chi_0$) if 
\begin{equation}
\tau \ll \sqrt{\frac{30\sqrt{3}}{11}} \chi_0^{-3/2}.
\end{equation}
This condition coincides with Eq.~(B24) in Ref.~\cite{artemenko2023continuous}.

Eqs.~\eqref{c3} and \eqref{c4} can be used to calculate the quantum correction to the Poisson distribution. Measuring time in units of $1/W(\chi_0)$, i.e., absorbing the factor $M_0(\chi_0)$ into $\tau$, one obtains to leading order
\begin{eqnarray}
N(\tau) &=& \tau \left(1 - \frac{b}{2} \tau \right),
\label{Na}
\\
P_n(\tau) &=& \frac{N^n e^{-N}}{n!}
\nonumber
\\
&\times & \left\{ 1+\frac{k_2}{2N^2} \left[ n(n-1) - 2 n N + N^2\right] \right\}  
\\
&\simeq& \frac{\tau^n e^{-\tau}}{n!}
\left[ 1+\frac{b}{2} n(\tau - n + 1)  \right] , 
\label{PnB}
\end{eqnarray}
where $b = - (32/75)\chi^2_0$ and $k_2=-b\tau^2$. Eqs.~\eqref{Na} and \eqref{PnB} coincide with Eqs.~(B14) and (B15) in Ref.~\cite{artemenko2025statistical}.
\section{Linear Compton scattering}
\label{sec:appendix_3}

For a plane-wave laser pulse, the envelope can be expressed as a function of the laser phase
\begin{equation}
    \varphi(\mathbf{r},t)=     \omega_L\left(         t-\frac{\mathbf{n}_L\cdot\mathbf{r}}{c}     \right),
\end{equation}
where $\mathbf{n}_L$ is the unit vector along the laser propagation direction. The emission probability in Eq.~\eqref{eq:linear_emission_rate_1} is averaged over the rapid oscillations of the laser carrier, retaining the dependence on the local envelope amplitude. Unlike the quantum nonlinearity parameter $\chi$, the Compton recoil parameter $\eta$ is independent of the laser amplitude for a given electron momentum and laser frequency. For a locally monochromatic plane wave, the peak value of $\chi$ over a carrier cycle is related to $\eta$ by
\begin{equation}
    \chi_{\mathrm{peak}}=\frac{a_0\eta}{2}.
\end{equation}
Thus, whereas $a_0$ determines the importance of nonlinear effects associated with the interaction with the laser field, $\eta$ characterizes the importance of quantum recoil in an individual Compton scattering event.
The factor $1-\beta\cos\psi_{\mathrm{col}}$ in Eq.~\eqref{eq:linear_emission_rate_1} accounts for the relative flux of incident laser photons encountered by the electron. Indeed, the total scattering rate can be expressed as
\begin{equation}
    W =  \sigma_{\mathrm{KN}} n_Lc(1-\beta\cos\psi_{\mathrm{col}}),
\end{equation}
where
\begin{eqnarray}
\sigma_{\mathrm{KN}} &=& 2\pi r_e^2 \left[ \frac{1+x}{x^2}
\left(\frac{2(1+x)}{1+2x} - \frac{\ln(1+2x)}{x} \right) \right.
\nonumber
\\
&+& \left. \frac{\ln(1+2x)}{2x} - \frac{1+3x}{(1+2x)^2}
\right], \qquad x=\frac{\eta}{2},
\label{eq:KN}
\end{eqnarray}
is the total Klein--Nishina cross section, whose argument $x$ is the incident photon energy in the electron rest frame in units of $mc^2$, $r_e=e^2/(m c^2)$ is the classical electron radius, and
$n_L$ is the effective photon number density of the laser pulse,
\begin{equation}
    n_L=\frac{I_L}{c\hbar\omega_L},     \qquad   I_L=\frac{cE_L^2}{8\pi},
\end{equation}
with $I_L$ the cycle-averaged laser intensity (Gaussian units are used throughout). Equation~\eqref{eq:KN} reproduces the integral of Eq.~\eqref{eq:linear_emission_rate_1} over $s$ exactly, and reduces to the Thomson cross section $\sigma_{\mathrm{T}}=8\pi r_e^2/3$ for $\eta \to 0$.

The dimensionless angular variable $s$ can be defined as
\begin{equation}
    s=\frac{1-\cos\Theta_*}{2},     \qquad 0\leq s\leq1,
\end{equation}
where $\Theta_*$ is the scattering angle between the incident and outgoing photons in the electron rest frame. In terms of laboratory-frame quantities, this variable is given by Eq.~\eqref{s}. For a head-on collision with an ultrarelativistic electron ($\gamma\gg1$), Eq.~\eqref{s} reduces to Eq.~\eqref{sl} in the small-angle emission region.

In the classical Thomson limit ($\eta\rightarrow0$), Eq.~\eqref{eq:linear_emission_rate_1} reduces to 
\begin{eqnarray}
    \frac{dW_{\mathrm{Th}}}{ds}    & =&     \frac{\alpha a_0^2\omega_L}{2}  (1-\beta\cos\psi_{\mathrm{col}}) g(s),
    \\
    g(s) &=& 1-2 s + 2 s^2.
\end{eqnarray}
Integrating over $s$ yields the total emission probability rate
\begin{equation}
    W_{\mathrm{Th}}=     \frac{\alpha a_0^2\omega_L}{3}     (1-\beta\cos\psi_{\mathrm{col}}).
    \label{eq:thomson_total_rate}
\end{equation}
Taking into account the variation of the laser phase along the electron trajectory,
\begin{equation}
    \frac{d\varphi}{dt}     =     \omega_L(1-\beta\cos\psi_{\mathrm{col}}),
\end{equation}
one can express the mean number of photons emitted by an electron traversing a plane-wave laser pulse in the Thomson limit  as
\begin{equation}
    N_{\mathrm{ph}}=     \frac{\alpha}{3}     \int_{\varphi_i}^{\varphi_f}     a_0^2(\varphi)\,d\varphi.
    \label{eq:thomson_photon_number_envelope}
\end{equation}
For a pulse of constant amplitude, this expression reproduces the known relation
\begin{equation}
    N_{\mathrm{ph}}=     \frac{2\pi}{3}\alpha a_0^2N_{\mathrm{periods}}, 
    \label{eq:thomson_number_of_photons}
\end{equation}
where $N_{\mathrm{periods}}$ is the number of laser carrier cycles traversed by the electron.
For a laser pulse with a $\cos^2$ field envelope, the corresponding photon yield in the Thomson limit is reduced to $3/8$ of that for a constant-amplitude pulse with the same peak amplitude and full duration.

To account for the leading intensity-dependent modification of the scattered photon energy, we introduce the cycle-averaged electron four-momentum (quasimomentum) in a monochromatic, linearly polarized plane wave
(see, e.g., Refs.~\cite{heinzl2020locally,blackburn2023simulations}),
\begin{equation}
    Q^\mu=     p^\mu+     \frac{m^2c^2a_0^2}{4p^\nu k_{L,\nu}}k_L^\mu,
    \label{eq:linear_quasimomentum}
\end{equation}
where $p^\mu$ and $k_L^\mu$ are the four-momenta of the incident electron and laser photon, respectively. The corresponding effective electron mass satisfies
\begin{equation}
    m_*^2=m^2\left(1+\frac{a_0^2}{2}\right).
\end{equation}
The effective mass arises from the oscillatory motion of the electron in the laser field and should be distinguished from its rest mass.

For the first harmonic of Compton scattering in a monochromatic plane wave, the conservation of four-momentum is expressed as
\begin{equation}
    Q^\mu+k_L^\mu=Q'^\mu+k_\gamma^\mu,
\end{equation}
where $k_\gamma^\mu$ is the four-momentum of the scattered photon. Using the condition $Q^2=Q'^2=m_*^2c^2$, one obtains the scattered photon energy
\begin{equation}
    E_\gamma= \frac{\hbar \omega_L(1-\beta\cos\psi_{\mathrm{col}})}
    {(1-\beta\cos\theta)+ \left( \frac{\hbar\omega_L}{\gamma m c^2}+ \frac{a_0^2}{4\gamma^2 (1-\beta\cos\psi_{\mathrm{col}})} \right)(1-\cos\zeta)     },
    \label{eq:linear_photon_energy_full}
\end{equation}
For a slowly varying laser pulse, the local amplitude $a_0$ is evaluated at the position and at the time of the scattering event.

For a head-on collision with an ultrarelativistic electron, this reduces to
\begin{equation}
    E_\gamma\simeq   \frac{4\gamma^2 \hbar \omega_L s}     {1+(\eta+a_0^2/2)s}.
    \label{eq:linear_photon_energy_headon}
\end{equation}
The terms proportional to $\eta$ and $a_0^2/2$ in the denominator account for quantum recoil and the intensity-dependent shift of the first harmonic, respectively.
In the strictly linear limit, the intensity-dependent correction is neglected, and Eq.~\eqref{eq:linear_photon_energy_full} reduces to the conventional Compton energy--angle relation. Retaining the intensity-dependent correction to the photon kinematics while employing the leading-order emission probability rate~\eqref{eq:linear_emission_rate_1} constitutes a partial finite-intensity approximation, since the corresponding corrections to the emission probability and contributions from higher harmonics are not included. A systematic description of these effects requires a more general treatment, such as the locally monochromatic approximation~\cite{heinzl2020locally,blackburn2023simulations}.

\bibliography{refs}
\end{document}